\documentclass[%
 aip,
 amsmath,amssymb,
 reprint,%
]{revtex4-1}

\renewcommand{\selectlanguage}[1]{}
\usepackage{graphicx}
\usepackage{dcolumn}
\usepackage{bm}
\usepackage{standalone}
\usepackage{tikz}
\usepackage{pgffor}

\usepackage[utf8]{inputenc}
\usepackage[T1]{fontenc}
\usepackage{etoolbox}

\usepackage{amsmath}
\usepackage{physics}
\usepackage{comment}
\usepackage{dsfont}

\makeatletter
\def\@email#1#2{%
 \endgroup
 \patchcmd{\titleblock@produce}
  {\frontmatter@RRAPformat}
  {\frontmatter@RRAPformat{\produce@RRAP{*#1\href{mailto:#2}{#2}}}\frontmatter@RRAPformat}
  {}{}
}%
\makeatother
\begin{document}

\preprint{AIP/123-QED}

\title[Article]{Quantum master equations for excitation energy transfer: the bath-state ansatz approach}
\author{M. Bruschi}
\email{matteo.bruschi@matfyz.cuni.cz}
\author{T. Man\v{c}al}%
\affiliation{Faculty of Mathematics and Physics, Charles University, Prague, Czech Republic}

\date{\today}

\begin{abstract}
Quantum master equations are the standard tool for describing excitation energy transfer, providing both an efficient simulation strategy and an intuitive interpretative framework.
Their derivation typically relies on the projection-operator technique, whose formalism allows only limited control over the approximations on the bath evolution.
In this work, we develop an alternative approach, based on a formal decomposition of the total density matrix, that provides direct control over the extent of such approximations.
By partitioning the Hamiltonian into reference and interaction parts, we derive an exact time-nonlocal quantum master equation in an arbitrary basis.
Then, introducing a bath-state ansatz, we explicitly describe the approximate bath evolution and evaluate the tensors using cumulant expansion.
Through the simultaneous perturbative treatment of the resonance coupling and the system-bath interaction, the method generalizes standard excitation energy transfer theories, namely F\"{o}rster and modified Redfield theories, to both population and coherence dynamics, while accounting for non-equilibrium bath, non-secular, and coherent initial-condition effects.
\end{abstract}

\maketitle

\section{Introduction}
\label{sec:Introduction}

Excitation energy transfer (EET) in molecular systems is a paradigmatic problem in the theory of open quantum systems.\cite{breuer_theory_2002}
Its dynamics is governed by the interplay between the resonance coupling among the molecules and their interaction with a bath of solvent and intramolecular vibrational degrees of freedom (DOF). 
In this context, quantum master equations (QMEs) for the reduced density matrix (RDM) represent the standard approach, providing both an effective computational strategy and an intuitive interpretative framework to investigate EET.\cite{valkunas_photosynthetic_2000, may_charge_2011, valkunas_molecular_2013}
Depending on which interaction can be treated perturbatively, two limiting regimes can be distinguished, each associated with a reference basis of pointer states.\cite{schlosshauer_decoherence_2007, mancal_decade_2020}
In F\"{o}rster theory, the resonance coupling is treated perturbatively and the system-bath interaction exactly; EET then occurs between localized electronic states on each molecule, which form the site basis.\cite{forster_energiewanderung_1946, yang_influence_2002}
In Redfield theory, the system-bath coupling is treated perturbatively and the resonance coupling exactly; EET then occurs between delocalized electronic states among molecules, which form the exciton basis.\cite{yang_influence_2002, ishizaki_adequacy_2009}
Modified Redfield theory combines elements from both: it is formulated in the exciton basis, but only the off-diagonal part of the system–bath interaction is treated perturbatively, while the diagonal part is included exactly.\cite{zhang_exciton-migration_1998, yang_influence_2002}
For this reason, it is often regarded as interpolating between the F\"{o}rster and Redfield limits.\cite{yang_influence_2002}

A systematic derivation of the QME in different EET regimes can be performed using the projection-operator technique,\cite{zhang_exciton-migration_1998, yang_influence_2002, renger_relation_2002, jang_theory_2008, olsina_electronic_2010} which yields formally exact equations in both time-nonlocal (TNL)\cite{nakajima_quantum_1958, zwanzig_ensemble_1960} and time-local (TL) forms.\cite{shibata_generalized_1977}
In this technique, a projection operator partitions the total density matrix into a relevant part, which is propagated explicitly, and an irrelevant part, whose influence on the dynamics is treated implicitly.
The specific choice of the projection operator determines which elements of the RDM are described by the resulting QME.\cite{lai_simulating_2021}
Typically, the relevant part comprises the full system RDM, while the irrelevant part represents the bath.
This is the case in the standard derivation of Redfield theory, which retains the full RDM through the Argyres–Kelley projection operator.\cite{argyres_theory_1964}
However, other choices are possible, in which some components of the RDM are assigned to the irrelevant part.
For instance, F\"{o}rster and modified Redfield theories rely on a population-based projection operator, which assigns the coherences to the irrelevant part.\cite{sparpaglione_dielectric_1988}
Consequently, these EET theories do not provide, on their own, an explicit QME for coherences.
In this regard, various extensions have been proposed, either introducing a phenomenological QME for coherences that accounts for pure-dephasing and Lindblad-type lifetime-induced dephasing,\cite{hwang-fu_coherent_2015, chang_accuracy_2015} or reconstructing the coherence dynamics a posteriori from the irrelevant part of the total density matrix.\cite{trushechkin_calculation_2019, liang_extended_2026} 
However, neither approach yields a microscopically derived QME for coherences that includes non-secular effects. 

Although the projection-operator technique is formally exact, the resulting equations can be solved exactly only for a few special models,\cite{breuer_theory_2002, de_vega_dynamics_2017} and otherwise require input from numerically exact simulations.\cite{shi_new_2003, sayer_compact_2023, mulvihill_road_2021}
Therefore, practical applications of the method often rely on second-order perturbation theory,\cite{zhang_exciton-migration_1998, yang_influence_2002, renger_relation_2002, jang_theory_2008, olsina_electronic_2010} although some higher-order extensions have also been proposed.\cite{jang_fourth-order_2002, ten_hoven_fourth-order_2026, gelzinis_fourth-order_2026}
In this context, the accuracy of such an approximation depends on the choice of the projection operator, offering a route to improve upon standard EET theories.
For instance, the influence of a non-equilibrium bath state has been investigated within F\"{o}rster and modified Redfield theories.\cite{seibt_ultrafast_2017,dinh_lineshape_2016} 
However, the role of the bath state within the projection-operator technique is generally obscured by its abstract formalism and by the lack of control over the bath evolution during the RDM propagation.

Numerically exact methods offer another approach to the dynamics of open quantum systems. 
Examples include the hierarchical equations of motion (HEOM),\cite{tanimura_time_1989, tanimura_numerically_2020} multilayer multiconfiguration time-dependent Hartree (ML-MCTDH),\cite{wang_multilayer_2003, manthe_multilayer_2008} and the quasi-adiabatic propagator path integral (QUAPI).\cite{makri_tensor_1995}
Owing to their accuracy, these methods have become the gold standard, particularly in the intermediate regime, where perturbative approaches may be unreliable.
However, numerically exact methods are often computationally expensive and lack transparency.
For instance, they do not provide directly EET rates, which arise naturally in the context of QMEs.
The analytical expressions of these rates reveal their explicit dependence on the parameters governing the EET process.
For this reason, improving and extending the QME framework remains as important as ever in the era of numerically exact simulations.

In this work, we introduce an alternative method for the microscopic derivation of QMEs, based on a formal decomposition of the total density matrix into RDM elements and their relative bath-state operators.
In this way, the bath state and its evolution during the RDM propagation become explicit, which in principle provides greater control over the extent of further approximations.
Starting from an exact equation of motion (EOM) for the total density matrix and partitioning the total Hamiltonian into reference and interaction parts, we derive a formally exact QME for the RDM.
By introducing a bath-state ansatz, we then obtain approximate QMEs, which we evaluate using the cumulant expansion.
These QMEs provide both population and coherence dynamics, while accounting for non-equilibrium bath, non-secular, and coherent initial-condition effects induced by ultrafast excitation.
In contrast to the projection-operator technique, where the initial-condition term can usually be eliminated by a suitable choice of the projection operator, in our approach this term is an inherent part of the QMEs and cannot be removed.
It describes how initial coherences influence the subsequent dynamics, an effect recently demonstrated for F\"{o}rster theory.\cite{meyer-molleringhof_forster_2026}

Motivated by the concept of preferred basis,\cite{zurek_pointer_1981, schlosshauer_decoherence_2007} we derive QMEs in an arbitrary orthonormal basis.
This basis need not coincide with either the site or the exciton basis implicitly assumed by standard EET theories.
This freedom allows a simultaneous perturbative treatment of both the resonance coupling and the system-bath interaction.
Depending on the choice of basis, the framework provides generalizations of standard EET theories, namely F\"{o}rster and modified Redfield theories.
A similar setting based on the projection-operator technique has recently been reported.\cite{kimura_extended_2024, liang_extended_2026, yatsuda_quantum_2026} 

Considering a molecular dimer prepared in an initial coherent superposition, as generated by ultrafast excitation, we benchmark the population and coherence dynamics predicted by the derived QMEs against numerically exact results to assess the validity and limitations of the method.

The remainder of this work is organized as follows.
In Sec.~\ref{sec:Theory}, we introduce the Frenkel exciton model, the exact EOM for the total density matrix, and the partitioning of the total Hamiltonian into reference and interaction parts.
We then employ a formal decomposition of the total density matrix to derive an exact QME for the RDM.
By invoking a bath-state ansatz, we obtain an approximate TNL-QME and, through time-localization, its TL counterpart.
In Sec.~\ref{sec:results}, we apply the methodology to a molecular dimer, analyze the elements of the QME tensors, and benchmark the population and coherence dynamics against numerically exact results.
In Sec.~\ref{sec:discussion}, we discuss the regimes of validity and the limitations of the present QMEs.
Finally, in the Conclusions, we summarize our findings and outline the directions for future work.

\section{Theory}
\label{sec:Theory}

\subsection{Frenkel exciton model}
\label{sec:Frenkel_model}

In the framework of open quantum systems, the total Hamiltonian is generally partitioned as\cite{breuer_theory_2002}
\begin{equation}
    \hat{H} = \hat{H}_{\mathrm{S}} + \hat{H}_{\mathrm{B}} + \hat{H}_{\mathrm{S-B}},
    \label{eq:total_Hamiltonian}
\end{equation}
where $\hat{H}_{\mathrm{S}}$, $\hat{H}_{\mathrm{B}}$, and $\hat{H}_{\mathrm{S-B}}$ are the system, bath, and system-bath interaction parts, respectively.
In the context of EET, the system generally comprises the electronic DOF of a molecular aggregate of $N$ molecules.
Each molecule is described as a two-level system with an electronic ground $\ket{g_{n}}$ and excited state $\ket{e_{n}}$, where $n= 1,\dots,N$.
Depending on the number of excitations, the states can be divided into different manifolds: the common ground state, in which all molecules are in the ground state, $\ket{g} = \bigotimes_{n} \ket{g_{n}}$; the single-exciton manifold, in which one molecule is in the excited state while the others are in the ground state, $\ket{n} = \ket{e_{n}} \bigotimes_{m\neq n} \ket{g_{m}}$; the two-exciton manifold, in which two molecules are in the excited state while the others are in the ground state, $\ket{nm} = \ket{e_{n}} \ket{e_{m}} \bigotimes_{k\neq n,m} \ket{g_{k}}$; and so on.
In the following, we focus in particular on the single-exciton manifold $\{ \ket{n} \}_{n}$, while the extension to multi-exciton manifolds has been considered elsewhere.\cite{bruschi_multi-exciton_2026}
The system is described by the Frenkel Hamiltonian,\cite{valkunas_photosynthetic_2000, may_charge_2011, valkunas_molecular_2013}
\begin{equation}
    \hat{H}_{\mathrm{S}} = \sum_{n} \epsilon_{n} \ketbra{n}{n} + \sum_{n} \sum_{m \neq n} J_{nm} \ketbra{n}{m},
    \label{eq:system_Hamiltonian}
\end{equation}
where $\epsilon_{n}$ is the site energy of the $n$-th molecule and $J_{nm}$ is the resonance coupling between molecules $n$ and $m$.

The bath, which typically comprises intramolecular vibrations and solvent DOF, is modeled as an ensemble of independent quantum harmonic oscillators described by the Hamiltonian,
\begin{equation}
    \hat{H}_{\mathrm{B}} = \sum_{n} \sum_{\xi} \frac{\hbar \omega_{n\xi}}{2} \left( \hat{p}^{2}_{n\xi} + \hat{q}^{2}_{n\xi} \right),
    \label{eq:bath_Hamiltonian}
\end{equation}
where $\omega_{n\xi}$ is the angular frequency, and $\hat{q}_{n\xi}$ and $\hat{p}_{n\xi}$ are the (dimensionless) position and momentum operators of the $\xi$-th mode associated with the $n$-th molecule.

The system-bath interaction is assumed to be bilinear and diagonal in the site basis, as described by the Hamiltonian,
\begin{equation}
    \hat{H}_{\mathrm{S-B}} = \sum_{n} \Delta \hat{V}_{nn} \ketbra{n}{n},
    \label{eq:system_bath_Hamiltonian}
\end{equation}
where $\Delta \hat{V}_{nn} =  - \sum_{\xi} \hbar \omega_{n\xi} d_{n\xi} \hat{q}_{n\xi}$ is the energy-gap operator, and $d_{n\xi}$ is the (dimensionless) displacement of the $\xi$-th mode of the $n$-th molecule.
Due to the system-bath interaction, the bath Hamiltonian becomes effectively state-dependent, $\hat{H}_{\mathrm{B}}^{(n)} = \hat{H}_{\mathrm{B}} + \Delta \hat{V}_{nn}$.
Moreover, the vertical site energy, $\epsilon_{n} = \epsilon_{n}^{0} + \hbar \lambda_{n}$, corresponds to the electronic site energy $\epsilon_{n}^{0}$ renormalized by the reorganization energy $\hbar \lambda_{n} = \sum_{\xi} \frac{\hbar \omega_{n\xi}}{2} d_{n\xi}^{2}$, which quantifies the strength of the system-bath interaction.

For a Gaussian bath, the system-bath interaction is completely described by the energy-gap time-correlation function,\cite{breuer_theory_2002}
\begin{equation}
    C_{nnmm}(t) = \frac{1}{\hbar^{2}} \Tr_{\mathrm{B}}\{ \Delta \hat{V}_{nn}^{(\mathrm{B})}(t) \Delta \hat{V}_{mm}^{(\mathrm{B})}(0) \hat{w}^{(\mathrm{eq})} \},
    \label{eq:time_correlation_function}
\end{equation}
where $\Tr_{\mathrm{B}}\{ \cdot \}$ is the trace over the bath DOF, $\Delta\hat{V}_{nn}^{(\mathrm{B})}(t) = e^{+ \frac{i}{\hbar} \hat{H}_{\mathrm{B}} t} \Delta\hat{V}_{nn} e^{- \frac{i}{\hbar} \hat{H}_{\mathrm{B}} t}$ is the energy-gap operator in the interaction picture with respect to the bath Hamiltonian, and $\hat{w}^{(\mathrm{eq})} = e^{-\beta \hat{H}_{\mathrm{B}}}/Z$ is the equilibrium bath-state operator at the inverse temperature $\beta = (k_{\mathrm{B}} T)^{-1}$, and $Z = \Tr_{\mathrm{B}} \{ e^{-\beta \hat{H}_{\mathrm{B}}} \}$ is the partition function.
The lineshape function is defined as
\begin{equation}
    g_{nnmm}(t) = \int_{0}^{t} dt' \int_{0}^{t'} dt'' C_{nnmm}(t''),
    \label{eq:lineshape_function}
\end{equation}
which naturally arises from the cumulant expansion.\cite{mukamel_principles_1995}
For later convenience, we also introduce its time derivatives, namely $\dot{g}_{nnmm}(t) = \int_{0}^{t} dt' C_{nnmm}(t')$ and $\ddot{g}_{nnmm}(t) = C_{nnmm}(t)$.

\subsection{Equation of motion for the total density matrix}
\label{sec:EOM}

The total density matrix $\hat{W}(t)$ evolves unitarily under the Liouville--von Neumann equation,
\begin{equation}
    \frac{d}{dt} \hat{W}(t) = - \frac{i}{\hbar} [ \hat{H}, \hat{W}(t) ],
    \label{eq:LvN_equation}
\end{equation}
where $[\cdot, \cdot]$ denotes the commutator.
The total Hamiltonian [Eq.~\eqref{eq:total_Hamiltonian}] can be repartitioned as
\begin{equation}
    \hat{H} = \hat{H}_{0} + \hat{H}_{\mathrm{I}},
    \label{eq:Hamiltonian_splitting}
\end{equation}
where $\hat{H}_{0}$ is the reference Hamiltonian, whose dynamics can be treated exactly, and $\hat{H}_{\mathrm{I}}$ is the interaction Hamiltonian, which is eventually treated perturbatively.
Formally integrating Eq.~\eqref{eq:LvN_equation} in the interaction picture with respect to $\hat{H}_{0}$ and substituting the result back, we obtain an exact EOM for the total density matrix,\cite{meyer-molleringhof_forster_2026} which serves as the starting point for the subsequent treatment,
\begin{equation}
\begin{split}
    \frac{d}{dt} \hat{W}(t) =& - \frac{i}{\hbar} [ \hat{H}_{0}, \hat{W}(t) ] - \frac{i}{\hbar} [ \hat{H}_{\mathrm{I}}, U_{0}(t) \hat{W}(0) U_{0}^{\dagger}(t) ] \\ 
    &- \frac{1}{\hbar^{2}} \int_{0}^{t} d\tau [\hat{H}_{\mathrm{I}}, U_{0}(\tau) [\hat{H}_{\mathrm{I}}, \hat{W}(t - \tau) ] U_{0}^{\dagger}(\tau) ].
\end{split}
\label{eq:identity}
\end{equation}
Here, $U_{0}(t) = e^{-\frac{i}{\hbar} \hat{H}_{0} t}$ is the time-evolution operator with respect to the reference Hamiltonian.
This is a formal identity of the Liouville--von Neumann equation [Eq.~\eqref{eq:LvN_equation}] and consists of three terms.
The first term describes the unitary evolution of the total density matrix under the reference Hamiltonian $\hat{H}_{0}$.
The second is an inhomogeneous term, which is first order in the interaction Hamiltonian $\hat{H}_{\mathrm{I}}$ and depends on the initial condition $\hat{W}(0)$.
The third term is time-nonlocal, since it involves the total density matrix at previous times, $\hat{W}(t - \tau)$.
Although it is explicitly second order in the interaction Hamiltonian, it contains all orders in $\hat{H}_{\mathrm{I}}$.

\subsection{Reference and interaction Hamiltonian}
\label{sec:ref_int_H}

The partition of the total Hamiltonian into reference and interaction parts [Eq.~\eqref{eq:Hamiltonian_splitting}] is not unique.
To specify its form, we first introduce an arbitrary orthonormal basis $\{ \ket{a} \}_{a}$, with states $\ket{a} = \sum_{n} c_{n}^{a} \ket{n}$ and coefficients $c_{n}^{a} = \braket{n}{a}$.

Expressing the total Hamiltonian in this basis, we define the reference Hamiltonian as its diagonal part,
\begin{equation}
    \hat{H}_{0} = \sum_{a} \left( \epsilon_{a} + \Delta \hat{V}_{aa} + \hat{H}_{\mathrm{B}}\right) \ketbra{a}{a},
    \label{eq:reference_Hamiltonian}
\end{equation}
which contains the energies $\epsilon_{a} = \mel{a}{\hat{H}_{\mathrm{S}}}{a}$, the diagonal system-bath coupling $\Delta \hat{V}_{aa} = \sum_{n} \Delta\hat{V}_{nn} \abs{c_{n}^{a}}^{2}$, and the bath Hamiltonian $\hat{H}_{\mathrm{B}}$.
Conversely, the interaction Hamiltonian is defined as the off-diagonal part,
\begin{equation}
    \hat{H}_{\mathrm{I}} = \sum_{a} \sum_{b\neq a} \left(\Delta J_{ab} + \Delta \hat{V}_{ab} \right) \ketbra{a}{b},
    \label{eq:interaction_Hamiltonian}
\end{equation}
which contains both the residual resonance coupling $\Delta J_{ab} = \mel{a}{\hat{H}_{\mathrm{S}}}{b}$ and the off-diagonal system-bath coupling $\Delta \hat{V}_{ab} = \sum_{n} \Delta\hat{V}_{nn} c_{n}^{a*} c_{n}^{b}$ in the arbitrary basis.

The time-evolution operator with respect to the reference Hamiltonian is then
\begin{equation}
    U_{0}(t) = \sum_{a} U_{a}(t) \ketbra{a}{a} = \sum_{a} e^{-\frac{i}{\hbar} \epsilon_{a} t} u_{a}(t) \ketbra{a}{a},
\end{equation}
where
\begin{equation}
    u_{a}(t) = e^{- \frac{i}{\hbar} \left( \hat{H}_{\mathrm{B}} + \Delta \hat{V}_{aa} \right) t} = e^{- \frac{i}{\hbar} \hat{H}_{\mathrm{B}} t} e_{+}^{- \frac{i}{\hbar} \int_{0}^{t} d\tau \Delta \hat{V}_{aa}^{(\mathrm{B})}(\tau)}
\end{equation}
is the bath propagator associated with state $a$, and the subscript $+$ denotes time-ordering.\cite{mukamel_principles_1995}
Analogously, the energy-gap time-correlation function [Eq.~\eqref{eq:time_correlation_function}] and the lineshape function [Eq.~\eqref{eq:lineshape_function}] can also be expressed in the arbitrary basis as
\begin{align}
    C_{abcd}(t) &= \sum_{n,m} C_{nnmm}(t) c_{n}^{a*} c_{n}^{b} c_{m}^{c*} c_{m}^{d}, \\
    g_{abcd}(t) &= \sum_{n,m} g_{nnmm}(t) c_{n}^{a*} c_{n}^{b} c_{m}^{c*} c_{m}^{d}.
\end{align}
Note that the arbitrary basis $\{ \ket{a} \}_{a}$ includes the site basis $\{ \ket{n} \}_{n}$ and the exciton basis $\{ \ket{\alpha} \}_{\alpha}$ as limiting cases.

\begin{figure}
  \centering
  \includegraphics[width=\columnwidth, alt={Two diagrams, (a) and (b), with time running upward from 0 to t. Both start from the density matrix element ket c bra d, which evolves under the respective bath propagators. At time t, an interaction with the interaction Hamiltonian occurs, either (a) on the ket, giving ket a bra d, or (b) on the bra, giving ket c bra b.}]{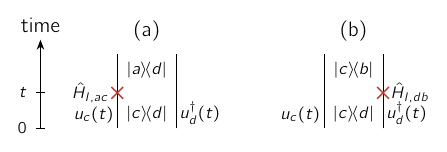}
  \caption{Double-sided Feynman diagrams representing the time-correlation functions contributing to the initial-condition tensor $\mathcal{I}_{ab,cd}(t)$ [Eq.~\eqref{eq:Initial_condition_tensor}].}
  \label{fig:FD_I}
\end{figure}

\subsection{Formal decomposition of the total density matrix}
\label{sec:formal_decomposition}

We now introduce the formal decomposition of the total density matrix on which our approach is based.
In an arbitrary basis, the total density matrix can be expanded as
\begin{equation}
    \hat{W}(t) = \sum_{a,b} \hat{W}_{ab}(t) \ketbra{a}{b},
\end{equation}
where $\hat{W}_{ab}(t) = \mel{a}{\hat{W}(t)}{b}$ is the (non-normalized) bath-state operator.
Each of these operators can be factorized, yielding
\begin{equation}
    \hat{W}(t) = \sum_{a,b} \rho_{ab}(t) \hat{w}_{ab}(t) \ketbra{a}{b},
\label{eq:formal_decomposition}
\end{equation}
in terms of the RDM elements 
\begin{equation}
    \rho_{ab}(t) = \Tr_{\mathrm{B}}\{ \hat{W}_{ab}(t) \},
    \label{eq:reduced_density_matrix}
\end{equation}
whose diagonal ($a = b$) and off-diagonal ($a \neq b$) elements are the populations and coherences, and its relative (normalized) bath-state operator\cite{meyer-molleringhof_forster_2026}
\begin{equation}
    \hat{w}_{ab}(t) = \frac{\hat{W}_{ab}(t)}{\Tr_{\mathrm{B}}\{ \hat{W}_{ab}(t) \}} = \frac{\hat{W}_{ab}(t)}{\rho_{ab}(t)}.
    \label{eq:normalized_bath_state_operator}
\end{equation}
Although this decomposition is exact, its practical application requires an ansatz for the bath-state operators $\hat{w}_{ab}(t)$, as discussed later in Sec.~\ref{sec:bath_state_ansatz}.
With the ansatz, the denominator in Eq.~\eqref{eq:normalized_bath_state_operator} is no longer the RDM element $\rho_{ab}(t)$, but merely a normalization factor.

\begin{figure*}
  \centering
  \includegraphics[width=\textwidth,alt={Four double-sided Feynman diagrams, (a) to (d), with time running upward. All start from ket c bra d, interact with the interaction Hamiltonian at time t minus tau, evolve under the bath propagators for a time tau, and interact again at time t. The two interactions act on the ket in (a), first on the ket and then on the bra in (b), in the reverse order in (c), and on the bra in (d), ending in ket a bra d, ket a bra b, ket a bra b, and ket c bra b, respectively.}]{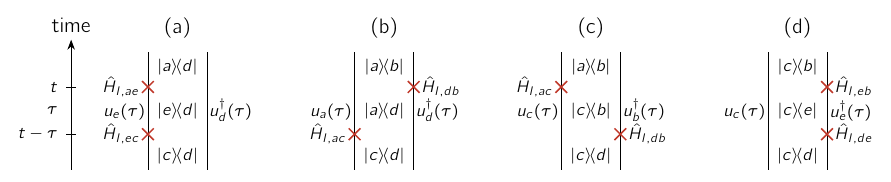}
  \caption{Double-sided Feynman diagrams representing the time-correlation functions entering the memory-kernel tensor $\mathcal{M}_{ab,cd}(t, \tau)$ [Eq.~\eqref{eq:Memory_kernel_tensor}].}
  \label{fig:FD_M}
\end{figure*}

\subsection{Time-nonlocal quantum master equation (TNL-QME)}  \label{sec:TNL_QME}

Starting from the EOM [Eq.~\eqref{eq:identity}], we take the element $\mel{a}{\cdot}{b}$, trace over the bath DOF, and use the formal decomposition [Eq.~\eqref{eq:formal_decomposition}] to obtain the exact TNL-QME for the RDM,
\begin{equation}
\begin{split}
    \frac{d}{dt} \rho_{ab}(t) =& - \mathcal{L}_{ab}(t) \rho_{ab}(t) - \sum_{cd} \mathcal{I}_{ab,cd}(t) \rho_{cd}(0) \\
    & - \sum_{cd} \int_{0}^{t} d\tau \mathcal{M}_{ab, cd}(t, \tau) \rho_{cd}(t - \tau),
\end{split}
\label{eq:TNL-QME}
\end{equation}
where each term follows directly from the corresponding one in the EOM [Eq.~\eqref{eq:identity}], as detailed in the supplementary material.

The Liouvillian tensor describes the coherent evolution and pure-dephasing process, 
\begin{equation}
    \mathcal{L}_{ab}(t) = i \omega_{ab} + \mathcal{D}_{ab}(t),
\end{equation}
where $\omega_{ab} = (\epsilon_{a} - \epsilon_{b}) / \hbar$ is the transition frequency and
\begin{equation}
    \mathcal{D}_{ab}(t) = \frac{i}{\hbar} \Tr_{\mathrm{B}}\{ (\Delta \hat{V}_{aa} - \Delta \hat{V}_{bb}) \hat{w}_{ab}(t) \}
\label{eq:Dephasing_tensor}
\end{equation}
is the pure-dephasing tensor.
Its real part gives the pure dephasing of coherences, while its imaginary part induces a time-dependent shift of the transition frequency $\omega_{ab}$.
Note that the pure-dephasing tensor vanishes for $\Delta \hat{V}_{aa} = \Delta \hat{V}_{bb}$, i.e., when the two states are coupled identically to the bath.

The initial-condition tensor acts on the initial RDM, generating an inhomogeneous term in the QME,
\begin{equation}
\begin{split}
   \mathcal{I}_{ab,cd}(t) =& \frac{i}{\hbar} \big[ \Tr_{\mathrm{B}}\{ \hat{H}_{\mathrm{I}, ac} u_{c}(t) \hat{w}_{cd}(0) u_{d}^{\dagger}(t) \} \delta_{db} \\
   &- \Tr_{\mathrm{B}}\{ u_{c}(t) \hat{w}_{cd}(0) u_{d}^{\dagger}(t) \hat{H}_{\mathrm{I}, db} \} \delta_{ac} \big] e^{-i \omega_{cd} t}.
\end{split}
\label{eq:Initial_condition_tensor}
\end{equation}
This tensor is explicitly linear in $\hat{H}_{\mathrm{I}}$ and intrinsically non-secular, since it feeds populations from the initial coherences and coherences from the initial populations. 
An analogous inhomogeneous term also arises in the projection-operator technique, but it vanishes whenever the projection operator reproduces the initial total density matrix exactly.
This is the case, e.g., for the Argyres--Kelley projector with a factorized initial state and the bath at equilibrium,\cite{argyres_theory_1964} which is why the initial-condition term is usually absent from the resulting QMEs. 
Nevertheless, it has been considered for population dynamics in the context of the polaron transformation.\cite{jang_theory_2008, jang_theory_2009} 
Conversely, since a suitable projector can almost always be found, the initial-condition term can also be deliberately eliminated, which yields simpler QMEs, e.g., for the nonlinear optical response.\cite{olsina_parametric_2012, mancal_quantum_2012} 
In the present approach, no projector is involved, and the initial-condition term follows directly from the formal decomposition of the total density matrix [Eq.~\eqref{eq:formal_decomposition}]. 
Its effect on the population and coherence dynamics is analyzed in detail in Sec.~\ref{sec:pop_coh_dynamics}.

Finally, the memory-kernel tensor reads
\begin{equation}
\begin{split}
    \mathcal{M}_{ab,cd}(t, \tau) =& \mathcal{M}_{ab,cd}^{(1)}(t, \tau) - \mathcal{M}_{ab,cd}^{(2)}(t, \tau) \\
    &- \mathcal{M}_{ab,cd}^{(3)}(t, \tau) + \mathcal{M}_{ab,cd}^{(4)}(t, \tau),
\end{split}
\label{eq:Memory_kernel_tensor}
\end{equation}
where
\begin{equation}
\begin{split}
    &\mathcal{M}_{ab,cd}^{(1)}(t, \tau) = \frac{1}{\hbar^{2}} \delta_{db} \\
    &\times \sum_{e} \Tr_{\mathrm{B}}\{ \hat{H}_{\mathrm{I}, ae} u_{e}(\tau) \hat{H}_{\mathrm{I}, ec} \hat{w}_{cd}(t - \tau) u_{d}^{\dagger}(\tau) \} e^{- i \omega_{ed} \tau}
\end{split}
\label{eq:M_1}
\end{equation}
and
\begin{equation}
\begin{split}
    &\mathcal{M}_{ab,cd}^{(2)}(t, \tau) = \frac{1}{\hbar^{2}} \\
    &\times \Tr_{\mathrm{B}}\{ u_{a}(\tau) \hat{H}_{\mathrm{I}, ac} \hat{w}_{cd}(t - \tau) u_{d}^{\dagger}(\tau) \hat{H}_{\mathrm{I}, db} \} e^{- i \omega_{ad} \tau},
\end{split}
\label{eq:M_2}
\end{equation}
while the remaining terms follow by complex conjugation, $\mathcal{M}_{ab,cd}^{(3)}(t, \tau) = \mathcal{M}_{ba,dc}^{(2)*}(t, \tau)$ and $\mathcal{M}_{ab,cd}^{(4)}(t, \tau) = \mathcal{M}_{ba,dc}^{(1)*}(t, \tau)$.
This tensor is explicitly second order in $\hat{H}_{\mathrm{I}}$ and accounts for population transfer and decay, lifetime-induced coherence decay, and various non-secular effects.

The time-correlation functions entering the initial-condition tensor [Eq.~\eqref{eq:Initial_condition_tensor}] and the memory-kernel tensor [Eq.~\eqref{eq:Memory_kernel_tensor}] can be conveniently represented by double-sided Feynman diagrams, shown in Figs.~\ref{fig:FD_I} and \ref{fig:FD_M}, respectively.\cite{mukamel_principles_1995, yang_influence_2002}
In these diagrams, time runs from bottom to top, and the vertical lines represent the \textit{bra} and \textit{ket} sides of the reduced density matrix.
Each cross denotes the application of the interaction Hamiltonian, which induces transitions between different states.  
In between, the bath evolves under the influence of the propagator $u_{a}(t)$.

Since no approximation has been invoked so far, these expressions remain exact, and the choice of the arbitrary basis $\{ \ket{a} \}_{a}$ is merely a matter of representation.
The basis becomes physically relevant only once a bath-state ansatz is introduced (Sec.~\ref{sec:bath_state_ansatz}).

\begin{figure*}
    \centering
    \includegraphics[width=0.75\linewidth, alt={Three panels plotted against the mixing angle theta from 0 to pi/4. (a) Delta J_ab decreases almost linearly from positive to negative, crossing zero at pi/8. (b) kappa_aabb rises sigmoidally from 0 to 0.5. (c) kappa_abbb rises from 0 to a maximum of 0.25 at pi/8 and returns to 0. Dashed lines show the leading-order approximations near both limits: quadratic in (b) and linear in (c).}]{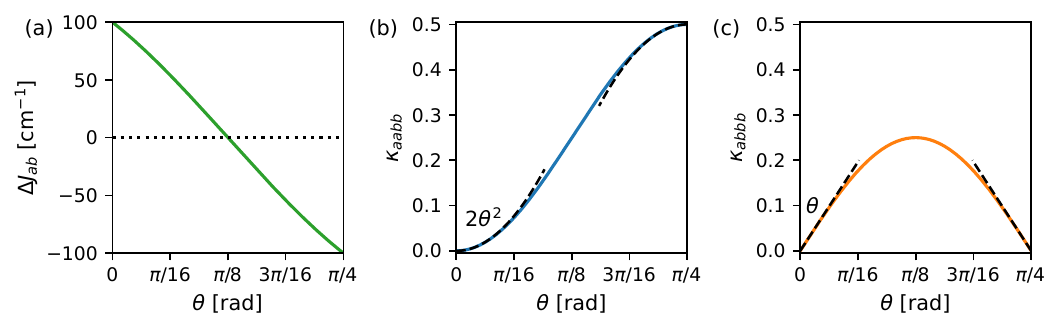}
    \caption{Dependence of (a) $\Delta J_{ab}$, (b) $\kappa_{aabb}$, and (c) $\kappa_{abbb}$ on the mixing angle $\theta$ (solid lines), together with the leading-order approximation in the completely localized and delocalized limits (dashed lines). Parameters: $J = 100$~cm$^{-1}$, $\Delta = 100$~cm$^{-1}$.}
    \label{fig:kappa_factor}
\end{figure*}

\subsection{Time-local quantum master equation (TL-QME)}
\label{sec:TL_QME}

The TNL-QME contains the time convolution over the RDM at earlier times, which is often impractical for numerical propagation.
Therefore, we derive a TL-QME by time-localizing the convolution.
To this end, we move to the interaction picture with respect to the Liouvillian tensor and assume that $\rho_{cd}^{(\mathrm{I})}(t)$ varies slowly, so that $\rho^{(\mathrm{I})}_{cd}(t - \tau) \approx \rho^{(\mathrm{I})}_{cd}(t)$, from which we obtain
\begin{equation}
    \rho_{cd}(t - \tau) \approx e^{+ \int_{t - \tau}^{t} ds \mathcal{L}_{cd}(s)} \rho_{cd}(t).
\end{equation}
Substituting this relation into the TNL-QME [Eq.~\eqref{eq:TNL-QME}] yields the TL-QME
\begin{equation}
\begin{split}
    \frac{d}{dt} \rho_{ab}(t) =& - \mathcal{L}_{ab}(t) \rho_{ab}(t) - \sum_{cd} \mathcal{I}_{ab,cd}(t) \rho_{cd}(0) \\
    & - \sum_{cd} \mathcal{R}_{ab, cd}(t) \rho_{cd}(t),
\end{split}
\end{equation}
where the relaxation tensor reads
\begin{equation}
    \mathcal{R}_{ab, cd}(t) = \int_{0}^{t} d\tau \mathcal{M}_{ab,cd}(t, \tau) e^{+ \int_{t - \tau}^{t} ds \mathcal{L}_{cd}(s)}.
    \label{eq:relaxation_tensor}
\end{equation}
The time-localization procedure is possible only if the integrand in Eq.~\eqref{eq:relaxation_tensor} decays in $\tau$, which in practice is guaranteed only for population transfer.
In this case, the exponential reduces to unity and the element
\begin{equation}
\begin{split}
    &\mathcal{R}_{aa,cc}(t) = \int_{0}^{t} d\tau \mathcal{M}_{aa,cc}(t, \tau) = K_{ac}(t)
\end{split}
    \label{eq:rate}
\end{equation}
defines the time-dependent rates of population transfer $K_{ac}(t)$.
Depending on the choice of the basis, these rates reduce to those of non-equilibrium F\"{o}rster and modified Redfield theories,\cite{dinh_lineshape_2016, seibt_ultrafast_2017} as detailed in the supplementary material.
In contrast, lifetime-induced coherence decay and non-secular elements cannot be reliably time-localized in general.
Phenomenologically, the lifetime-induced coherence decay can be described using Lindblad theory,\cite{breuer_theory_2002}
\begin{equation}
    \mathcal{R}_{ab,ab}(t) = \frac{1}{2} [K_{aa}(t) + K_{bb}(t)],
\label{eq:phenomenological}
\end{equation}
as in the so-called coherent extensions of standard EET theories.\cite{hwang-fu_coherent_2015, chang_accuracy_2015}

\subsection{Bath-state ansatz}
\label{sec:bath_state_ansatz}

The tensors in Eqs.~\eqref{eq:Dephasing_tensor}--\eqref{eq:Memory_kernel_tensor} are exact, but they depend explicitly on the bath-state operator $\hat{w}_{ab}(t)$, whose exact evaluation would require solving the full dynamics of the total density matrix.
To avoid this issue, we introduce a bath-state ansatz, which prescribes an approximate time evolution of $\hat{w}_{ab}(t)$ and allows analytical evaluation of the tensors.

Assuming that the bath is initially at equilibrium in the electronic ground state, $\hat{w}_{ab}(0) = \hat{w}^{(\mathrm{eq})}$ and that, after ultrafast excitation, it evolves in the excited states, we adopt the following
ansatz\cite{meyer-molleringhof_forster_2026}
\begin{equation}
    \hat{w}_{ab}(t) \approx \hat{w}_{ab}^{(0)}(t) = \frac{u_{a}(t) \hat{w}^{(\mathrm{eq})} u_{b}^{\dagger}(t)}{\Tr_{\mathrm{B}}\{ u_{a}(t) \hat{w}^{(\mathrm{eq})} u_{b}^{\dagger}(t) \} },
    \label{eq:bath_state_ansatz}
\end{equation}
which describes the unperturbed bath evolution under the propagators associated with the states $a$ and $b$, and becomes exact for $\hat{H}_{\mathrm{I}} = 0$.
Note that different types of ansatz are also possible. 
For instance, the bath state need not be initially in the ground-state equilibrium $\hat{w}^{(\mathrm{eq})}$.
Instead, it could start from a bath state that carries a history, expressed through different time-evolution operators. 
In particular, the development of suitable ansatzes for problems in nonlinear spectroscopy is a matter of future work.

With the ansatz [Eq.~\eqref{eq:bath_state_ansatz}], the time-correlation functions in the tensors [Eqs.~\eqref{eq:Dephasing_tensor}--\eqref{eq:Memory_kernel_tensor}] can be evaluated analytically by cumulant expansion.\cite{mukamel_principles_1995}
The explicit expressions are given in Appendix~\ref{sec:cumulant_evaluation}.
With the bath-state ansatz, the expressions become approximate.
As a consequence, the choice of the basis is no longer merely a matter of representation, since different bases lead to different EET theories.
In particular, when the basis coincides with the site basis $\{ \ket{n} \}_{n}$ or the exciton basis $\{ \ket{\alpha} \}_{\alpha}$, the method yields extensions of F\"{o}rster and modified Redfield theories, respectively.

\section{Results}
\label{sec:results}

\subsection{Model system and parameters \label{sec:model}}

In the following, we apply our methodology to a molecular dimer ($N = 2$).
In the site basis, the total Hamiltonian reads
\begin{equation}
\begin{split}
    \hat{H} &= \hat{H}_{\mathrm{S}} + \hat{H}_{\mathrm{B}} + \hat{H}_{\mathrm{S-B}} \\
    &=\begin{bmatrix}
        \epsilon_{1} & J_{12} \\
        J_{21} & \epsilon_{2}
    \end{bmatrix}
    +
    \begin{bmatrix}
        \hat{H}_{\mathrm{B}} & 0 \\
        0 & \hat{H}_{\mathrm{B}}
    \end{bmatrix}
    +
    \begin{bmatrix}
        \Delta \hat{V}_{11} & 0 \\
        0 & \Delta \hat{V}_{22}
    \end{bmatrix},
\end{split}
\end{equation}
where $\epsilon_{n}$ are the site energies, $J_{12} = J_{21} = J$ is the resonance coupling, and $\Delta \hat{V}_{nn}$ are the energy-gap operators, with $n=1,2$.
In the following, we use the average energy $\overline{\epsilon} = \frac{\epsilon_{1} + \epsilon_{2}}{2}$ and the energy detuning $\Delta = \frac{\epsilon_{1} - \epsilon_{2}}{2}$.

In this case, the states of the arbitrary basis can be parametrized as
\begin{equation}
\begin{aligned}
    \ket{a} &= \phantom{-}\cos \theta \ket{1} + \sin \theta \ket{2}, \\
    \ket{b} &= -\sin \theta \ket{1} + \cos \theta \ket{2}, 
\end{aligned}
\end{equation}
where the mixing angle $0 \leq \theta \leq \frac{\pi}{4}$ controls the degree of delocalization, from complete localization ($\theta = 0$) to complete delocalization ($\theta = \frac{\pi}{4}$).
The arbitrary basis coincides with the site basis for $\theta = 0$, and with the exciton basis for $\theta_{\mathrm{ex}} = \frac{1}{2} \tan^{-1} \frac{J}{\Delta}$.

In the chosen basis, the total Hamiltonian can be decomposed into a reference and an interaction part,
\begin{equation}
\begin{split}
    \hat{H} =& \hat{H}_{0} + \hat{H}_{\mathrm{I}} \\
    =&\begin{bmatrix}
        \epsilon_{a} + \Delta \hat{V}_{aa} + \hat{H}_{\mathrm{B}} & 0 \\
        0 & \epsilon_{b} + \Delta \hat{V}_{bb} + \hat{H}_{\mathrm{B}}
    \end{bmatrix} \\
    & +
    \begin{bmatrix}
        0 & \Delta J_{ab} + \Delta \hat{V}_{ab} \\
        \Delta J_{ba} + \Delta \hat{V}_{ba} & 0
    \end{bmatrix},
\end{split}
\end{equation}
where $\epsilon_{a,b} = \overline{\epsilon} \pm (\Delta \cos2\theta + J \sin 2\theta)$, $\Delta J_{ab} = J\cos2\theta - \Delta\sin2\theta$ is the residual resonance coupling, and $\Delta\hat{V}_{ab} = \sum_{n} \Delta\hat{V}_{nn} c_{n}^{a*} c_{n}^{b}$ is the energy-gap operator in the reference basis.

For simplicity, we assume that the baths of the two molecules are identical and uncorrelated, so the energy-gap time-correlation function becomes $C_{nnmm}(t) = \delta_{nm} C(t)$.
In the reference basis, this gives $C_{abcd}(t) = C(t) \kappa_{abcd}$, with $\kappa_{abcd} = \sum_{n} c_{n}^{a*} c_{n}^{b} c_{n}^{c*} c_{n}^{d}$.
Since the Hamiltonian is symmetric, the coefficients $c_{n}^{a}$ can be chosen real, so that $\kappa_{abcd}$ becomes invariant under any permutation of its indices.
For a molecular dimer, the following relations hold for $a \neq b$: $\kappa_{aaaa} = \kappa_{bbbb} = 1 - \kappa_{aabb}$, and $\kappa_{aaab} = - \kappa_{abbb}$.

The bath is conveniently described by its spectral density $C''(\omega)$.
In the following, we adopt the Drude-Lorentz spectral density,\cite{mukamel_principles_1995}
\begin{equation}
    C''(\omega) = \frac{2 \lambda \gamma \omega}{\omega^{2} + \gamma^{2}},
\end{equation}
where $\gamma$ is the inverse bath correlation time.
The corresponding energy-gap time-correlation function can be obtained from the spectral density as\cite{breuer_theory_2002, may_charge_2011}
\begin{equation}
    C(t) = \int_{0}^{\infty} \tfrac{d\omega}{\pi} C''(\omega) \left[ \coth\big( \tfrac{\beta \hbar \omega}{2} \big) \cos(\omega t) - i \sin(\omega t) \right].
\end{equation}
For the Drude-Lorentz spectral density, $C(t)$ admits an exponential decomposition,\cite{mukamel_principles_1995, tanimura_numerically_2020}
{\small
\begin{equation}
C(t) = \sum_{k=0}^{\infty} c_{k} e^{- \nu_{k} t}, \quad c_k =
\begin{cases}
\lambda \gamma \left[\cot\!\left(\tfrac{\beta \hbar \gamma}{2}\right) - i \right] & (k = 0) \\
\tfrac{4 \lambda \gamma}{\beta \hbar} \tfrac{\nu_k}{\nu_k^2 - \gamma^2} & (k > 0)
\end{cases}
\end{equation}}
where $\nu_{0} = \gamma$ and $\nu_{k} = \tfrac{2 \pi k}{\beta \hbar}$ (for $k > 0$) are the Matsubara frequencies.
Note that this decomposition is not unique in general.\cite{ritschel_analytic_2014}
In the simulations, we use $\gamma = (30~\mathrm{fs})^{-1}$ and room temperature $T = 300$~K, while the values of energy detuning $\Delta$, resonance coupling $J$, and reorganization energy $\hbar \lambda$ are varied.

As the initial state, we consider a coherent superposition, as prepared by ultrafast excitation, with initial site populations $\rho_{11}(0) = 0.8$ and $\rho_{22}(0) = 0.2$, and initial coherences $\rho_{12}(0) = \rho_{21}(0) = \sqrt{\rho_{11}(0) \rho_{22}(0)} = 0.4$.
The RDM is propagated by solving the QME in the reference basis for each theory, i.e., the site basis for F\"{o}rster theory and the exciton basis for modified Redfield theory.

As a benchmark, the results are compared against numerically exact HEOM calculations performed with the \texttt{QuTiP} library,\cite{johansson_qutip_2012, lambert_qutip-bofin_2023} with additional details reported in the supplementary material.
Since these methods provide both populations and coherences, the results can then be transformed to any basis.

\begin{figure}
    \centering
    \includegraphics[width=\columnwidth, alt={Two panels showing the real and imaginary parts of the pure-dephasing tensor element as functions of time, for Förster theory in (a) and modified Redfield theory in (b). In both, the real part rises from zero and saturates, much lower in (b) than in (a), while the imaginary part is zero.}]{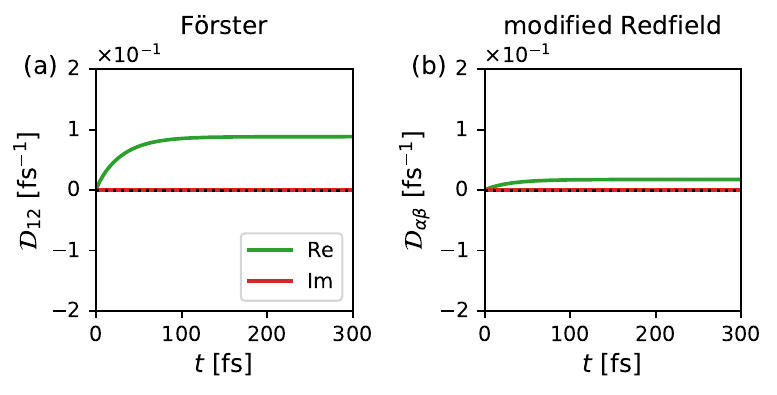}
    \caption{Elements of the pure-dephasing tensor $\mathcal{D}_{ab}(t)$ for (a) F\"{o}rster theory and (b) modified Redfield theory. Parameters: $\Delta = 50$~cm$^{-1}$, $J = 100$~cm$^{-1}$, $\hbar \lambda = 100$~cm$^{-1}$.}
    \label{fig:D_tensor}
\end{figure}

\subsection{Elements of the tensors}
\label{sec:elements_tens}

Before turning to the dynamics, we examine the individual elements of the tensors entering the QMEs [Eq.~\eqref{eq:TNL-QME}].
In the following, we focus on two limiting cases, namely F\"{o}rster and modified Redfield theories.
In F\"{o}rster theory, the basis consists of localized site states ($\theta = 0$), and the transitions are induced by resonance coupling $\Delta J_{ab}$.
In modified Redfield theory, the basis consists of delocalized exciton states ($\theta = \theta_{\mathrm{ex}}$), and the transitions are induced by off-diagonal energy-gap operators $\Delta \hat{V}_{ab}$, which enter through the lineshape function $g_{abcd}(t)$ and its derivatives.
In general, both kinds of perturbation may contribute to the transitions.\cite{kimura_extended_2024, liang_extended_2026, yatsuda_quantum_2026}

To guide the interpretation, Fig.~\ref{fig:kappa_factor} shows the dependence of the residual resonance coupling $\Delta J_{ab}$ and the factors $\kappa_{aabb}$ and $\kappa_{abbb}$ on the mixing angle $\theta$, between the limits of complete localization ($\theta = 0$) and delocalization ($\theta = \frac{\pi}{4}$).
The residual resonance coupling equals $J$ in the localized limit and vanishes at $\theta = \theta_{\mathrm{ex}}$, where the arbitrary basis coincides with the exciton basis (Fig.~\ref{fig:kappa_factor}a).
The factor $\kappa_{aabb}$ increases monotonically from zero in the localized limit to its maximum value of $\tfrac{1}{2}$ in the delocalized limit (Fig.~\ref{fig:kappa_factor}b).
In contrast, $\kappa_{abbb}$ vanishes in both limits and reaches its maximum value of $\tfrac{1}{4}$ at $\theta = \frac{\pi}{8}$ (Fig.~\ref{fig:kappa_factor}c).
Note that $\kappa_{aabb}$ approaches its limiting value quadratically, whereas $\kappa_{abbb}$ vanishes linearly (Fig.~\ref{fig:kappa_factor}b,c).

Fig.~\ref{fig:D_tensor} shows the element of the pure-dephasing tensor $\mathcal{D}_{ab}(t)$ acting on the coherence in both F\"{o}rster (Fig.~\ref{fig:D_tensor}a) and modified Redfield (Fig.~\ref{fig:D_tensor}b) theory.
In general, its real part causes coherence decay, whereas its imaginary part effectively shifts the oscillation frequency $\omega_{ab}$.
However, for a molecular dimer, the pure-dephasing tensor is purely real:
\begin{equation}
    \mathcal{D}_{ab}(t) = 2 (1 - 2 \kappa_{aabb}) \Re \dot{g}(t).
\end{equation}
In both cases, its amplitude starts from zero, since $\dot{g}(0) = 0$, and saturates at long times, since $\lim_{t \rightarrow \infty} \Re \dot{g}(t) = \Gamma$.\cite{mukamel_principles_1995}
In F\"{o}rster theory, $\kappa_{aabb} = 0$, so the pure-dephasing of the site coherence is twice that of the optical coherence (Fig.~\ref{fig:D_tensor}a).
In modified Redfield theory, $0 \leq \kappa_{aabb} \leq \frac{1}{2}$, so the pure-dephasing of the exciton coherence is generally reduced compared to the localized case (Fig.~\ref{fig:D_tensor}b).
Physically, delocalization partially correlates the energy fluctuations of the exciton states, which suppresses pure dephasing.
In the limit of complete localization ($\kappa_{aabb} = 0$), the same result as F\"{o}rster theory is recovered, while in the limit of complete delocalization ($\kappa_{aabb} = \frac{1}{2}$), the energy fluctuations are fully correlated and pure-dephasing vanishes.

\begin{figure}
    \centering
    \includegraphics[width=\columnwidth, alt={Four panels showing the real and imaginary parts of elements of the initial-condition tensor as functions of time, for Förster theory in (a, b) and modified Redfield theory in (c, d). The population elements (a, c) decay to zero, monotonically in Förster theory and with damped oscillations in modified Redfield theory. The coherence elements (b, d) are purely imaginary, constant in Förster theory and saturating at a finite value in modified Redfield theory.}]{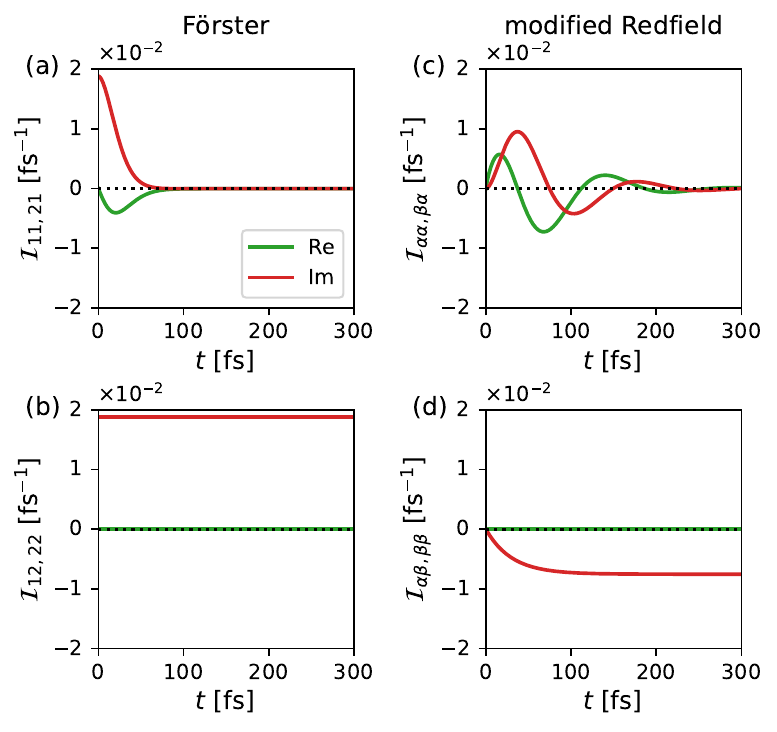}
    \caption{Elements of the initial-condition tensor $\mathcal{I}_{ab,cd}(t)$ for (a--b) F\"{o}rster theory and (c--d) modified Redfield theory. Parameters: $\Delta = 50$~cm$^{-1}$, $J = 100$~cm$^{-1}$, $\hbar \lambda = 100$~cm$^{-1}$.}
    \label{fig:I_tensor}
\end{figure}

\begin{figure*}
    \centering
    \includegraphics[width=\linewidth, alt={Eight panels showing the real and imaginary parts of elements of the memory-kernel tensor as functions of the delay time tau, for Förster theory in (a) to (d) and modified Redfield theory in (e) to (h). The imaginary part is zero throughout. In Förster theory, the population elements (a, b) decay to zero, while the coherence elements (c, d) are constant. In modified Redfield theory, all elements decay to zero, with damped oscillations for the population elements (e, f) and monotonically for the coherence elements (g, h).}]{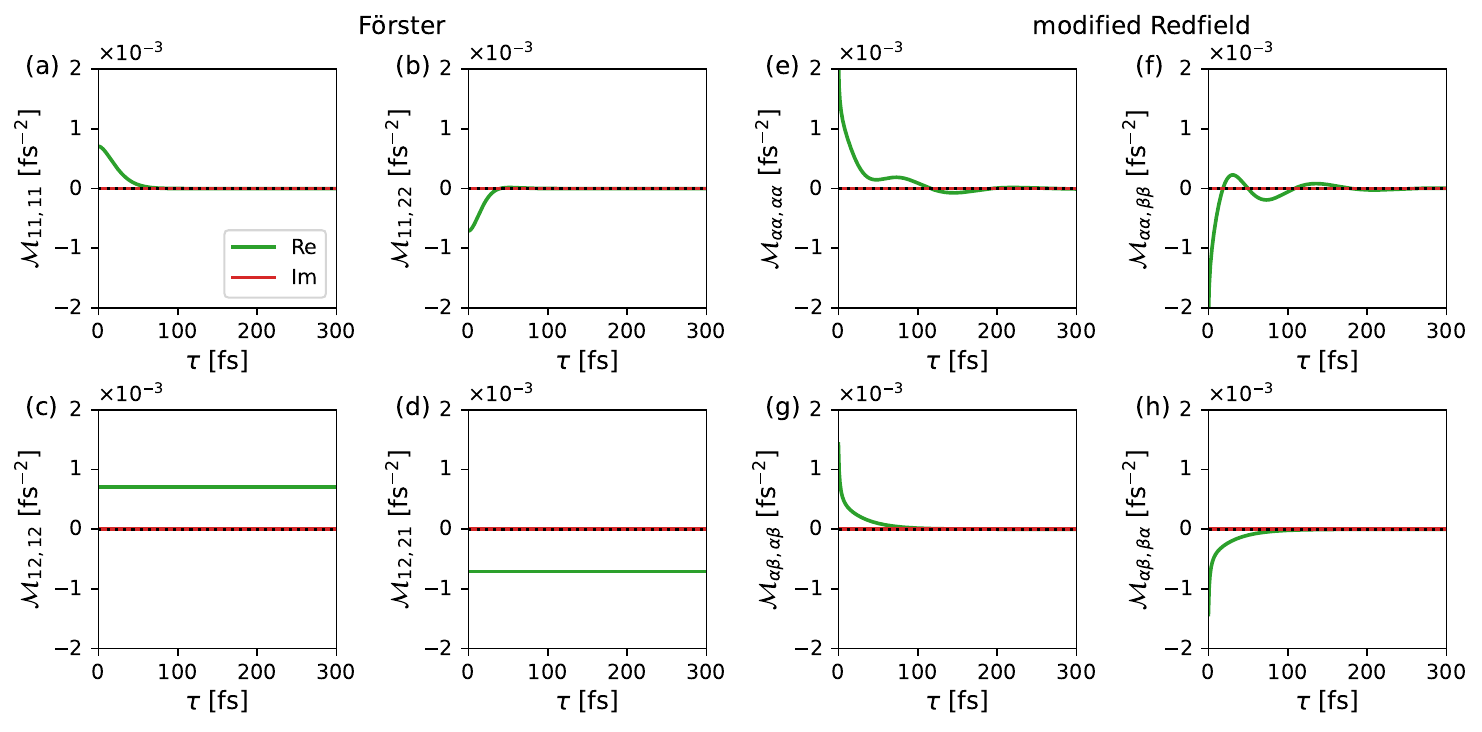}
    \caption{Elements of the memory-kernel tensor $\mathcal{M}_{ab,cd}(t, \tau)$ for (a--d) TNL-F\"{o}rster theory and (e--h) TNL-modified Redfield theory. Parameters: $\Delta = 50$~cm$^{-1}$, $J = 100$~cm$^{-1}$, $\hbar \lambda = 100$~cm$^{-1}$.}
    \label{fig:M_tensor}
\end{figure*}

Fig.~\ref{fig:I_tensor} shows the elements of the initial-condition tensor in F\"{o}rster (Fig.~\ref{fig:I_tensor}a,b) and modified Redfield (Fig.~\ref{fig:I_tensor}c,d) theory.
These elements are intrinsically non-secular, as they couple populations and coherences.
The element $\mathcal{I}_{ab,bb}(t)$ (Fig.~\ref{fig:I_tensor}b,d), which feeds a coherence from initial populations, is purely imaginary:
\begin{equation}
    \mathcal{I}_{ab,bb}(t) = i \left[ \tfrac{\Delta J_{ab}}{\hbar} + 2 \kappa_{abbb} \Im \dot{g}(t) \right].
    \label{eq:I_abbb}
\end{equation}
Here, the exponential reduces to unity, and the time dependence is determined entirely by the prefactor.
In F\"{o}rster theory, the amplitude is constant and equal to $\frac{\Delta J_{ab}}{\hbar}$ (Fig.~\ref{fig:I_tensor}b).
In modified Redfield theory, it starts from zero and saturates at long times, since $\lim_{t \rightarrow \infty} \Im \dot{g}(t) = -\lambda$ (Fig.~\ref{fig:I_tensor}d).\cite{zhang_exciton-migration_1998}
However, it vanishes identically in both limits of complete localization and delocalization, as $\kappa_{abbb} = 0$ (Fig.~\ref{fig:kappa_factor}c).
In contrast, the element $\mathcal{I}_{aa,ba}(t)$ (Fig.~\ref{fig:I_tensor}a,c), which feeds a population from an initial coherence, reads
{\small
\begin{equation}
    \mathcal{I}_{aa,ba}(t) = \left[ i \tfrac{\Delta J_{ab}}{\hbar} + 2 \kappa_{abbb} \Re \dot{g}(t) \right] e^{- i \omega_{ba} t - 2 (1 - 2\kappa_{aabb}) \Re g(t)}.
\end{equation}
}
This element is complex, and its real and imaginary parts oscillate and decay because of the exponential.
In F\"{o}rster theory, the imaginary part starts from $\frac{\Delta J_{ab}}{\hbar}$, while the real part is initially zero (Fig.~\ref{fig:I_tensor}a).
In modified Redfield theory, both parts start from zero and, as for $\mathcal{I}_{ab,bb}(t)$, the amplitude vanishes in both limits (Fig.~\ref{fig:I_tensor}c).
Note that, in the limit of complete delocalization ($\kappa_{aabb} = \frac{1}{2}$), the exponential no longer decays.
However, the two factors approach this limit differently: $\kappa_{aabb}$ approaches it quadratically, whereas $\kappa_{abbb}$ vanishes linearly (Fig.~\ref{fig:kappa_factor}b,c).
Therefore, close to complete delocalization, the oscillations become long-lived, while their amplitude is still finite.

In Fig.~\ref{fig:M_tensor}, we show the elements of the memory-kernel tensor for both the TNL-F\"{o}rster (Fig.~\ref{fig:M_tensor}a-d) and TNL-modified Redfield theories (Fig.~\ref{fig:M_tensor}e-h).
The elements describing population decay, $\mathcal{M}_{aa,aa}$ (Fig.~\ref{fig:M_tensor}a,e), and population transfer, $\mathcal{M}_{aa,bb}(t, \tau)$ (Fig.~\ref{fig:M_tensor}b,f), are real by construction.
For population transfer, we have
{\small
\begin{equation}
\begin{split}
    &\mathcal{M}_{aa,bb}(t, \tau) = - 2 \Re \mathcal{M}_{aa,bb}^{(2)}(t, \tau) \\
    &=- 2 \Re \Big\{ \Big\{ \kappa_{aabb} \ddot{g}(\tau) + \left[ \tfrac{\Delta J_{ab}}{\hbar} + 2 \kappa_{abbb} \big( \Im \dot{g}(t) + i \dot{g}(\tau) \big) \right] \\
    &\qquad\qquad \times \left[ \tfrac{\Delta J_{ab}}{\hbar} + 2 \kappa_{abbb} \big( \Im \dot{g}(t - \tau) + i \dot{g}(\tau) \big) \right] \Big\} \\
    &\qquad\qquad  \times e^{- i \omega_{ab} \tau - 2 (1 - 2\kappa_{aabb}) \left\{ i \Im g(t - \tau) - i \Im g(t) + g(\tau) \right\} } \Big\} ,
\end{split}
\end{equation}
}
which oscillates and decays along $\tau$ because of the complex exponential.
In TNL-F\"{o}rster theory, the amplitude starts from $-2 \big(\frac{\Delta J_{ab}}{\hbar}\big)^2$ (Fig.~\ref{fig:M_tensor}b).
In TNL-modified Redfield theory, it is generally finite.
It vanishes in the completely localized limit, where $\kappa_{aabb} = \kappa_{abbb} = 0$, whereas in the completely delocalized limit it reduces to that of Redfield theory, $\mathcal{M}_{aa,bb}(\tau) = -2\Re C_{abba}(\tau)\, e^{-i\omega_{ab}\tau}$.
In contrast, the elements involving coherence are complex in general.
These include coherence decay, $\mathcal{M}_{ab,ab} (t, \tau)$ (Fig.~\ref{fig:M_tensor}c,g) and the non-secular element that couples a coherence to its complex conjugate, $\mathcal{M}_{ab,ba}(t, \tau)$ (Fig.~\ref{fig:M_tensor}d,h).
For lifetime-induced coherence dephasing, the memory-kernel element reads
{\small
\begin{equation}
\begin{split}
    \mathcal{M}_{ab,ab}(t, \tau) = \mathcal{M}&_{ab,ab}^{(1)}(t, \tau) + \mathcal{M}_{ba,ba}^{(1)*}(t, \tau)\\
    =2 \Big\{ \kappa_{aabb} \Re \ddot{g}(\tau) &+ \left[ \tfrac{\Delta J_{ab}}{\hbar} + i 2 \kappa_{abbb} \left( \Re \dot{g}(t) - \Re \dot{g}(\tau) \right) \right] \\
    &\times \left[ \tfrac{\Delta J_{ab}}{\hbar} + i 2 \kappa_{abbb} \Re \dot{g}(t - \tau) \right] \Big\},
\end{split}
\end{equation}}
where the exponential reduces to unity, so that the time dependence is again determined by the prefactor.
Since the imaginary part arises only from cross terms between $\Delta J_{ab}$ and $\kappa_{abbb}$, these elements are real in both limiting theories.
In TNL-F\"{o}rster theory, the amplitude is constant and equal to $2 \big(\frac{\Delta J_{ab}}{\hbar}\big)^{2}$ (Fig.~\ref{fig:M_tensor}c).
In TNL-modified Redfield theory, it decays in $\tau$ as $\ddot{g}(\tau)$ vanishes and $\Re \dot{g}(\tau)$ approaches $\Re \dot{g}(t)$ (Fig.~\ref{fig:M_tensor}g).
This element vanishes in the localized limit, whereas in the delocalized limit $\kappa_{abbb} = 0$, so its time dependence is given only by $\ddot{g}(\tau)=C(\tau)$, as in Redfield theory.
Note that this expression has no direct relation to the phenomenological form of lifetime-induced coherence dephasing obtained from population-transfer rates used in coherent extensions of EET theories [Eq.~\eqref{eq:phenomenological}].\cite{chang_accuracy_2015, hwang-fu_coherent_2015}

\subsection{Population and coherence dynamics}
\label{sec:pop_coh_dynamics}

The crucial test for the derived QMEs is how accurately they can reproduce the exact dynamics.
For the dimer, the Förster limit of the present QMEs coincides with that reported in Ref.~\onlinecite{meyer-molleringhof_forster_2026}, whose population and coherence dynamics were benchmarked against HEOM.
Here, we therefore focus primarily on modified Redfield theory and present further examples of F\"{o}rster theory alongside it for comparison.
To quantify the agreement, we introduce the quality $Q_{ab}^{\mathcal{X}} = 1 - D_{ab}^{\mathcal{X}}$, where
\begin{equation}
    D_{ab}^{\mathcal{X}} = \max_{t \in [t_{\mathrm{min}}, t_{\mathrm{max}}]} \big| \mathcal{X} \big[ \rho_{ab}^{\mathrm{QME}}(t) - \rho_{ab}^{\mathrm{HEOM}}(t) \big] \big|,
\end{equation}
is the maximum deviation of the real ($\mathcal{X} = \Re$) or imaginary ($\mathcal{X} = \Im$) part of the RDM element $\rho_{ab}$ between the QME and HEOM within a given time window $[t_{\mathrm{min}}, t_{\mathrm{max}}]$.
The quality of each method is evaluated in its reference basis, namely the site basis $\{ \ket{n} \}$ for F\"{o}rster theory and the exciton basis $\{ \ket{\alpha} \}$ for modified Redfield theory.
In the following, we classify a method as accurate when $Q_{ab}^{\mathcal{X}} \geq 0.95$.

\begin{figure*}
    \centering
    \includegraphics[width=\linewidth, alt={Six panels. Panels (a) to (d) are color maps of the population quality as a function of the resonance coupling J and the reorganization energy, for TNL- and TL-Förster and TNL- and TL-modified Redfield theory. TNL-Förster is accurate almost everywhere, TL-Förster only at small J and large reorganization energy, TNL-modified Redfield only at large J and small reorganization energy, and TL-modified Redfield also at small J. Panels (e) and (f) show the population dynamics at the marked parameters, compared with HEOM. In the site basis, the TNL populations oscillate and match HEOM, whereas the TL populations relax without oscillating. In the exciton basis, the TL populations match HEOM, whereas the TNL populations overshoot and oscillate.}]{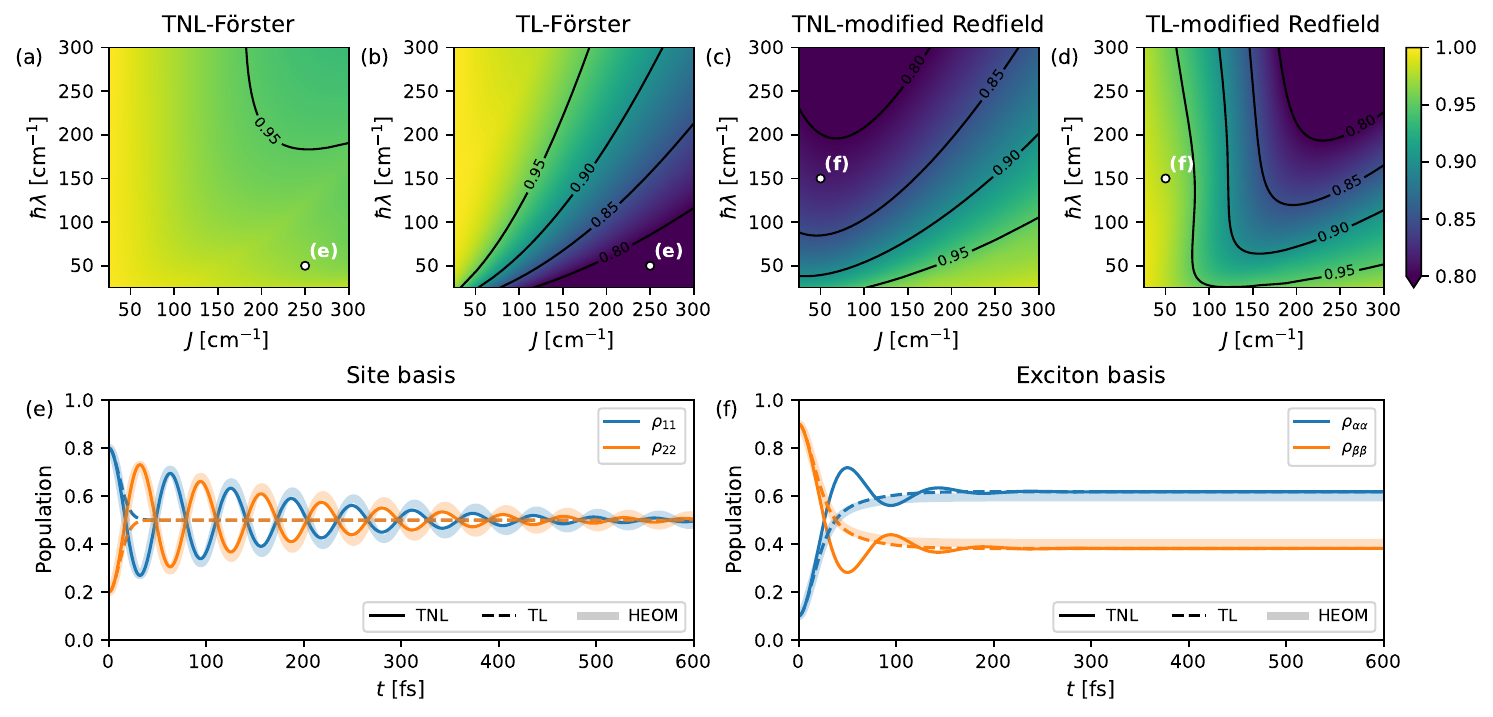}
    \caption{Population dynamics for a homodimer ($\Delta = 0$~cm$^{-1}$) from TNL- and TL-F\"{o}rster and modified Redfield theories. (a--d) Population quality maps $Q_{aa}^{\Re}$, evaluated over the time window $t \in [0, 300]$~fs, as a function of the resonance coupling $J$ and the reorganization energy $\hbar\lambda$, for (a) TNL- and (b) TL-F\"{o}rster theory and (c) TNL- and (d) TL-modified Redfield theory. (e) Site populations from TNL- and TL-F\"{o}rster theory for $J = 250$~cm$^{-1}$ and $\hbar\lambda = 50$~cm$^{-1}$. (f) Exciton populations from TNL- and TL-modified Redfield theory for $J = 50$~cm$^{-1}$ and $\hbar\lambda = 150$~cm$^{-1}$. Numerically exact HEOM results are used as a reference.}
    \label{fig:Q_pop_dE=0}
\end{figure*}

For populations, the main deviations from the exact results arise during the transient dynamics.
We first consider the case of a homodimer ($\Delta = 0$), for which the contribution of the initial-condition term to the populations vanishes for the considered model.
Fig.~\ref{fig:Q_pop_dE=0} shows the quality maps for the transient populations as a function of the resonance coupling $J$ and the reorganization energy $\hbar \lambda$ for the different theories.
TNL-F\"{o}rster theory reproduces the exact dynamics over a wide parameter range, except when $J$ and $\hbar \lambda$ are both large (Fig.~\ref{fig:Q_pop_dE=0}a).
Instead, TL-F\"{o}rster theory is accurate only in the region of small $J$ and large $\hbar \lambda$ (Fig.~\ref{fig:Q_pop_dE=0}b).
Outside this region, it overestimates both the damping of the oscillations and the relaxation to equilibrium compared with TNL-F\"{o}rster theory (Fig.~\ref{fig:Q_pop_dE=0}e).
In contrast, TNL-modified Redfield theory performs well at large $J$ and small $\hbar \lambda$ (Fig.~\ref{fig:Q_pop_dE=0}c), whereas TL-modified Redfield theory remains accurate also at small $J$, over a wide range of $\hbar \lambda$ (Fig.~\ref{fig:Q_pop_dE=0}d).
In this region, the TNL form overshoots the population transfer and produces spurious oscillations that are absent in the TL case (Fig.~\ref{fig:Q_pop_dE=0}f).

\begin{figure*}
    \centering
    \includegraphics[width=\linewidth, alt={Ten panels. Panels (a) to (h) are color maps of the population quality as a function of the resonance coupling J and the reorganization energy, for TNL- and TL-Förster and TNL- and TL-modified Redfield theory, with (top row) and without (bottom row) the initial-condition tensor. Including the initial-condition tensor enlarges the regions of high quality, especially at small J. Panels (i) and (j) show the population dynamics at the marked parameters, compared with HEOM. With the initial-condition tensor, the populations match HEOM, showing a short bump that delays the transfer in the site basis and a fast initial transfer in the exciton basis. Without it, the transfer is too early in the site basis and too slow in the exciton basis.}]{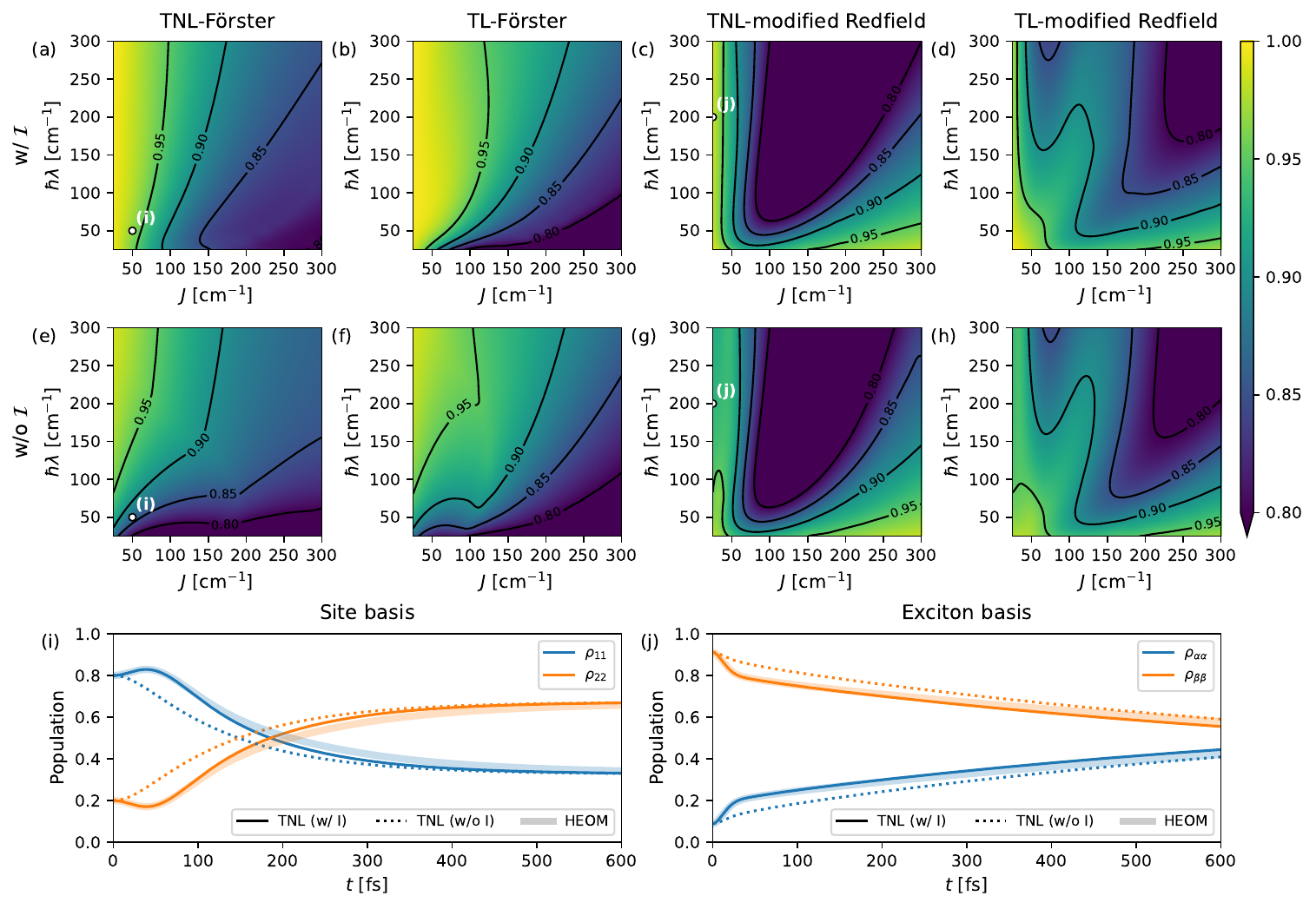}
    \caption{Population dynamics for a heterodimer ($\Delta = 75$~cm$^{-1}$) from TNL- and TL-F\"{o}rster and modified Redfield theories with and without the initial-condition tensor. (a--h) Population quality maps $Q_{aa}^{\Re}$, evaluated over the time window $t \in [0, 300]$~fs, as a function of the resonance coupling $J$ and the reorganization energy $\hbar\lambda$, for (a, e) TNL- and (b, f) TL-F\"{o}rster theory and (c, g) TNL- and (d, h) TL-modified Redfield theory, with (a--d) and without (e--h) the initial-condition tensor. (i) Site populations from TNL-F\"{o}rster theory with and without the initial-condition tensor for $J = 50$~cm$^{-1}$ and $\hbar \lambda = 50$~cm$^{-1}$. (j) Exciton populations from TNL-modified Redfield theory with and without the initial-condition tensor for $J = 25$~cm$^{-1}$ and $\hbar \lambda = 200$~cm$^{-1}$. Numerically exact HEOM results are used as a reference.}
    \label{fig:Q_pop_dE=150}
\end{figure*}

To assess the effect of the initial-condition tensor on populations, we now turn to the case of a heterodimer.
Fig.~\ref{fig:Q_pop_dE=150} shows the quality maps of the transient populations for $\Delta = 75$~cm$^{-1}$ for each theory, with and without the initial-condition tensor.
In general, including the initial-condition tensor extends the region of validity of these theories.
With it, both forms of F\"{o}rster theory remain accurate at small $J$ over a wide range of $\hbar \lambda$ (Fig.~\ref{fig:Q_pop_dE=150}a,b), whereas without it their quality deteriorates at small $\hbar \lambda$
(Fig.~\ref{fig:Q_pop_dE=150}e,f).
In F\"{o}rster theory, the initial-condition tensor  typically produces a bump in the population dynamics at short times, which systematically delays the population transfer (Fig.~\ref{fig:Q_pop_dE=150}i).\cite{meyer-molleringhof_forster_2026}
Instead, modified Redfield theory in both forms is accurate at large $J$ and small $\hbar \lambda$, where the exciton states are delocalized, and at small $J$, where the exciton states are localized similarly to F\"{o}rster theory (Fig.~\ref{fig:Q_pop_dE=150}c,d).
At small $J$, the initial-condition tensor extends the agreement from small $\hbar \lambda$ (Fig.~\ref{fig:Q_pop_dE=150}g,h) to the entire range considered (Fig.~\ref{fig:Q_pop_dE=150}c,d).
In this case, the initial-condition term speeds up the population transfer between exciton states (Fig.~\ref{fig:Q_pop_dE=150}j).
Note also that, in the intermediate regime, the TL form outperforms the TNL form, because it suppresses the spurious oscillations in the population transfer, as discussed above.

As reported in the supplementary material, all methods generally reproduce equilibrium populations more accurately than the transient dynamics, although the regions of validity of the different theories remain clearly recognizable.
This is expected since, in both forms, the equilibrium populations are determined by the time-integrated memory kernel [Eq.~\eqref{eq:rate}].
Furthermore, whether the initial-condition tensor is included is irrelevant for the equilibrium populations, as it decays in time (Fig.~\ref{fig:I_tensor}a,c) and thus affects only the transient dynamics.

\begin{figure*}
    \centering
    \includegraphics[width=\linewidth, alt={Ten panels. Panels (a) to (h) are color maps of the coherence quality as a function of the resonance coupling J and the reorganization energy, for the real and imaginary parts from TNL-Förster and TNL-modified Redfield theory, with (top row) and without (bottom row) the initial-condition tensor. Including the initial-condition tensor generally improves the quality at short times. Panels (i) and (j) show the coherence dynamics at the marked parameters, compared with HEOM. In the site basis, the initial-condition tensor corrects the phase of the imaginary part. In the exciton basis, it captures the initial rise but leads to incorrect non-zero values at long times.}]{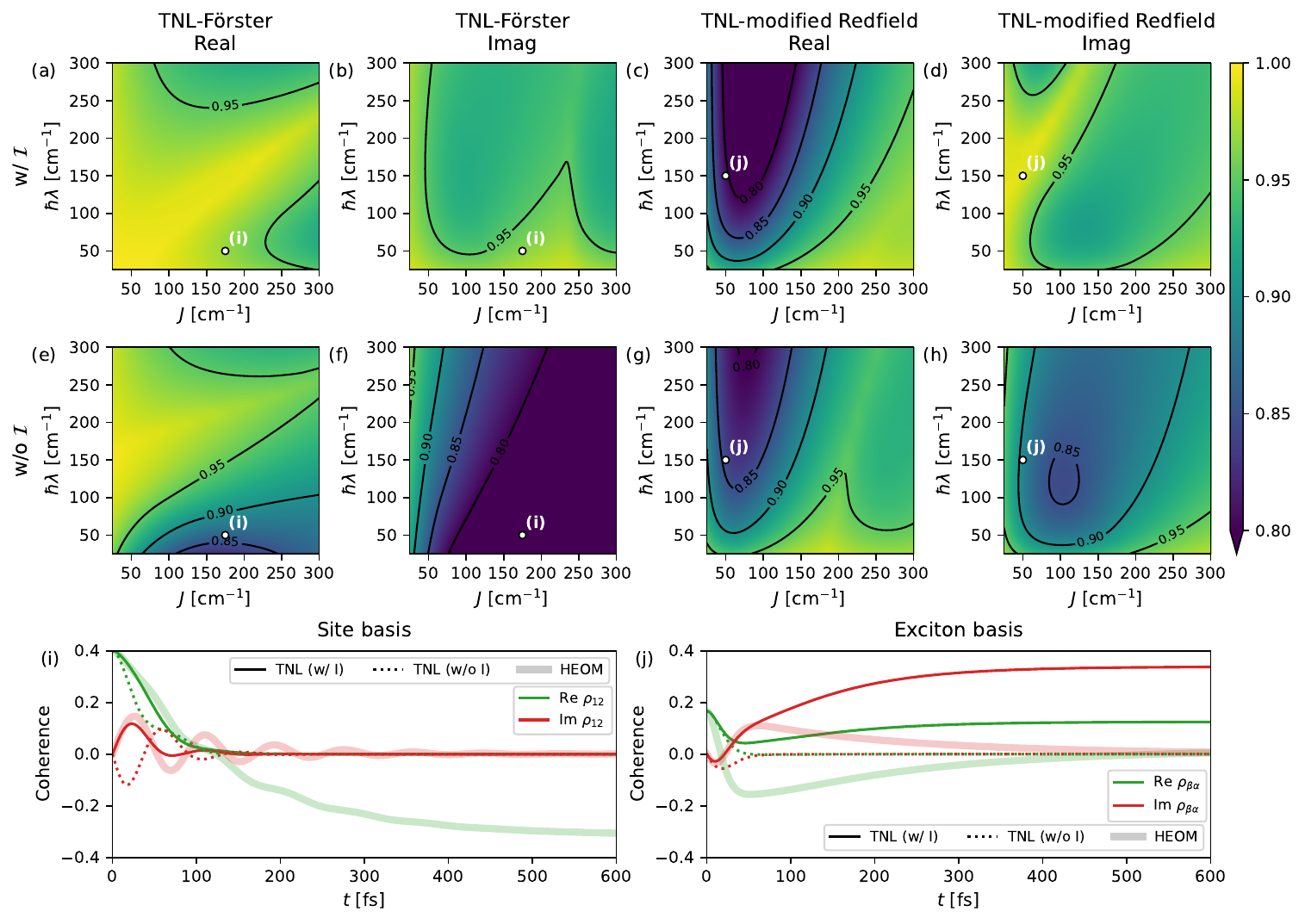}
    \caption{Coherence dynamics for a heterodimer ($\Delta = 75$~cm$^{-1}$) from TNL-F\"{o}rster and TNL-modified Redfield theories with and without the initial-condition tensor. (a--h) Coherence quality maps $Q_{ab}^{\Re}$ and $Q_{ab}^{\Im}$ for the real and imaginary parts, evaluated over the time window $t \in [0, 40]$~fs, as a function of the resonance coupling $J$ and the reorganization energy $\hbar\lambda$, for (a, b, e, f) TNL-F\"{o}rster theory and (c, d, g, h) TNL-modified Redfield theory, with (a--d) and without (e--h) the initial-condition tensor. (i) Site coherence from TNL-F\"{o}rster theory with and without the initial-condition tensor for $J = 175$~cm$^{-1}$ and $\hbar\lambda = 50$~cm$^{-1}$. (j) Exciton coherence from TNL-modified Redfield theory with and without the initial-condition tensor for $J = 50$~cm$^{-1}$ and $\hbar\lambda = 150$~cm$^{-1}$. Numerically exact HEOM results are used as a reference.}
    \label{fig:Q_coh_dE=150}
\end{figure*}

Finally, we consider the coherence dynamics obtained with the TNL-QME.
Fig.~\ref{fig:Q_coh_dE=150} shows the quality maps for the real and imaginary parts of the coherence in a heterodimer ($\Delta = 75$~cm$^{-1}$), obtained with TNL-F\"{o}rster and TNL-modified Redfield theories with and without the initial-condition tensor.
In general, coherences are reproduced less accurately than populations by our method.
Nevertheless, including the initial-condition tensor typically improves the quality at short times, especially for the imaginary part.
In TNL-F\"{o}rster theory, $\mathcal{I}$ extends the region where the real part is accurately described to small $\hbar \lambda$ (Fig.~\ref{fig:Q_coh_dE=150}a, e).
In this region, $\mathcal{I}$ slows down the decay of the real part, in agreement with the exact results (Fig.~\ref{fig:Q_coh_dE=150}i).
For the imaginary part, the improvement is even more pronounced (Fig.~\ref{fig:Q_coh_dE=150}b, f).
Without $\mathcal{I}$, the imaginary part displays an incorrect initial behavior, e.g., it can oscillate with opposite phase compared to the exact result (Fig.~\ref{fig:Q_coh_dE=150}i)
At equilibrium, TNL-F\"{o}rster theory correctly predicts a vanishing imaginary part, but the real part also decays to zero, whereas HEOM typically yields a finite value whose magnitude increases with $J$ (Fig.~\ref{fig:Q_coh_dE=150}i).
Furthermore, TNL-F\"{o}rster theory typically underestimates the oscillation frequency and the dephasing time.
In TNL-modified Redfield theory, the role of the initial-condition tensor is more ambiguous.
At short times, $\mathcal{I}$ typically improves the quality of both the real (Fig.~\ref{fig:Q_coh_dE=150}c, g) and the imaginary parts (Fig.~\ref{fig:Q_coh_dE=150}d, h).
For instance, it captures the initial rise of the imaginary part, which otherwise remains close to zero (Fig.~\ref{fig:Q_coh_dE=150}j).
However, when $\mathcal{I}$ is included, both parts of the coherence can settle to incorrect non-vanishing values at long times (Fig.~\ref{fig:Q_coh_dE=150}j), or even diverge.
TNL-modified Redfield theory can also overestimate the oscillation frequency and the dephasing time compared to the exact results.

\section{Discussion}
\label{sec:discussion}

The approach outlined in Sec.~\ref{sec:Theory}, whose validity we tested numerically in Sec.~\ref{sec:results}, allowed us to derive a QME for both populations and coherences, with a Hamiltonian partitioning compatible with both F\"{o}rster and modified Redfield theories. 
As discussed in the supplementary material, this result cannot be achieved directly within the projection-operator technique, because, after tracing over the bath, the back-transformation from the interaction picture can be performed only for the populations but not for the coherences.
Previous descriptions of coherences in F\"{o}rster and modified Redfield theories were based on a phenomenological QME, which combines pure dephasing with a Lindblad-type lifetime-induced coherence decay obtained from population-transfer rates [Eq.~\eqref{eq:phenomenological}].\cite{chang_accuracy_2015, hwang-fu_coherent_2015}
Alternatively, coherences were reconstructed from the irrelevant part of the total density matrix, expressed through population dynamics and bath evolution, without resorting to a QME.\cite{trushechkin_calculation_2019, liang_extended_2026}
In contrast, our approach based on the bath-state ansatz provides a microscopic and systematic derivation of a QME for the coherences, including the non-secular terms that couple population and coherence elements in the RDM.

The present QMEs represent the simplest version of the theory that can be obtained with the bath-state ansatz. 
In this version, the bath-state operator $\hat{w}_{ab}(t)$ is assumed to freely evolve in different electronic states $a$ and $b$ associated with the RDM element $\rho_{ab}(t)$. 
With this choice, the memory-kernel tensor for the populations coincides with that of the TNL version of non-equilibrium F\"{o}rster and modified Redfield theories.\cite{seibt_ultrafast_2017}
In addition, the bath-state ansatz method yields a memory-kernel tensor for the coherences and an initial-condition tensor.
Therefore, the approach provides direct insight into the assumptions regarding the bath dynamics underlying standard EET theories.

We emphasize that other ansatzes can be devised, for instance, to account for the bath evolution before the initial time of the QME propagation,\cite{olsina_parametric_2012, mancal_quantum_2012} or to describe how the bath state changes in response to the system evolution. 
Therefore, the present QMEs represent only one member of a whole family of QMEs. 
Comparing the results of these QMEs with the numerically exact dynamics provides a benchmark and practical guidance for developing more accurate descriptions of the bath state.

The bath-state ansatz in Eq.~\eqref{eq:bath_state_ansatz} represents the zeroth-order approximation in the interaction Hamiltonian.
As a result, the memory-kernel tensor [Eq.~\eqref{eq:Memory_kernel_tensor}] is of second order in the interaction Hamiltonian, as in standard EET theories.
Therefore, the regime of validity of the QMEs depends on which interaction is treated perturbatively.
F\"{o}rster theory treats the resonance coupling in the site basis as the perturbation, so the preferred basis remains close to the site basis.
This approach generally works well when the resonance coupling is small compared to the reorganization energy ($J < \hbar \lambda$).\cite{yang_influence_2002}
Instead, modified Redfield theory treats the off-diagonal elements of the system-bath interaction in the exciton basis as the perturbation.
Their magnitude scales with both the reorganization energy $\hbar\lambda$ and the factor $\kappa_{abcd}$, so it applies in two limiting regimes: when the reorganization energy is small compared to the resonance coupling ($\hbar\lambda < J$), so that the exciton states are delocalized, and when the resonance coupling is small compared to the energy detuning ($J < \Delta$), so that the exciton states are localized.\cite{yang_influence_2002, chang_accuracy_2015}
In this sense, modified Redfield theory can describe both the delocalized and localized regimes, consistent with the good agreement of TNL- and TL-modified Redfield theory with the exact dynamics in both limits.
However, the results also demonstrate that the interpolation between these limits largely fails in the intermediate parameter regime.

The comparison between TNL- and TL-QME reveals a qualitatively different behavior in F\"{o}rster and modified Redfield theories.
In F\"{o}rster theory, TNL-QME provides a better description of the dynamics because it retains the coherent oscillations that are rapidly damped in the TL form. 
This is particularly evident for the homodimer case $\Delta = 0$ (Fig.~\ref{fig:Q_pop_dE=0}a, b, e).
In contrast, in modified Redfield theory, TL-QME reproduces the transient dynamics more accurately by suppressing the spurious oscillations appearing in the TNL form.
In this case, it performs significantly better for small $J$ at $\Delta = 0$ and slightly better in the intermediate regime than its TNL counterpart.
In both cases, none of the theoretically expected conditions for their validity, as discussed above, are fulfilled.
Although the details remain unclear, the discrepancy between the TNL and TL forms can be traced back to the different resummations of the perturbative series prescribed by each form.
A similar situation was previously encountered in the context of Redfield theory.\cite{doll_conundrum_2008, olsina_electronic_2010, renger_relation_2002}

For population dynamics, including the initial-condition tensor extends the applicability of EET theories to coherent initial states in the reference basis. 
This improvement was recently reported for F\"{o}rster theory,\cite{meyer-molleringhof_forster_2026}
and here we demonstrate it also for modified Redfield theory.
As we have shown, initial coherences can slow down and speed up the short-time population transfer in F\"{o}rster and modified Redfield theories, respectively (Fig.~\ref{fig:Q_pop_dE=150}i, j).
Note that this effect, absent in standard EET theories, is not limited to short times, because the difference introduced in the initial behavior persists also at longer times prior to equilibrium.

Instead, coherence dynamics is predicted less accurately than population dynamics.
Including the initial-condition tensor improves coherences at short times.
Because the tensor is purely imaginary for coherences, it acts mainly on the imaginary part, although the improvement can carry over to the real part through the subsequent coherent evolution.
However, at long times, it brings no improvement in the F\"{o}rster theory or even worsens the agreement in the modified Redfield theory.
Since the long-time coherences are less accurate, each theory generally describes population dynamics best in its own reference basis, i.e., the site basis for F\"{o}rster theory and the exciton basis for modified Redfield theory.
Indeed, transforming the RDM to another basis mixes populations and coherences, so errors in the coherences in the reference basis can translate into errors in the populations in the transformed basis.

Despite these limitations, the coherence dynamics reveals how each theory describes exciton delocalization. 
TNL-F\"{o}rster theory typically underestimates both the oscillation frequency and the dephasing time of the coherences, indicating that it does not fully capture delocalization.
This is confirmed at equilibrium, where the real part of the site coherence always decays to zero compared to the exact result (Fig.~\ref{fig:Q_coh_dE=150}i), where finite real-valued equilibrium coherences in the site basis reflect exciton delocalization.\cite{smyth_measures_2012} 
Instead, TNL-modified Redfield theory typically overestimates both the oscillation frequency and the dephasing time, suggesting an overestimated delocalization during the dynamics. 
However, at equilibrium, it often predicts larger real-valued exciton coherences than the exact results.
Since such coherences reflect exciton localization, the equilibrium state is overly localized.
Therefore, the transient and equilibrium delocalization are not described consistently within the theory.
Indeed, a finite imaginary part of a stationary coherence can indicate the presence of a net population flux.\cite{wu_efficient_2012, yang_steady-state_2020} 
Since the systems considered here are not driven, they are expected to relax to thermal equilibrium, where such fluxes vanish, whereas the real parts of the coherence elements need not vanish.

To assess the coherence dynamics predicted by the present TNL-QME, we compare it with the phenomenological QME for coherences.\cite{hwang-fu_coherent_2015, chang_accuracy_2015}
The phenomenological equation combines pure dephasing and Lindblad-type lifetime-induced dephasing [Eq.~\eqref{eq:phenomenological}].
Both contributions lead to vanishing coherences in the reference basis, so that it coincides with the preferred basis in the sense of decoherence theory.\cite{schlosshauer_decoherence_2007, mancal_decade_2020}
In another basis, the RDM is generally expected to exhibit non-vanishing real-valued coherence at equilibrium.
As a result, the phenomenological description only holds where the reference basis is a good approximation to the preferred basis.
In principle, the TNL-QME presented here is not subject to this limitation, because the initial-condition and memory-kernel terms partially counteract the pure-dephasing term.
Therefore, despite the limited accuracy of the present approximation, the structure of the derived QMEs does not require the equilibrium coherences in the reference basis to vanish.
As shown in the supplementary material, the two descriptions coincide when the coherence decay is dominated by pure dephasing.
However, they may differ significantly when lifetime-induced coherence decay also contributes, in which case our method typically agrees better with the exact dynamics.

The present QMEs share some of the general limitations of perturbative QMEs. 
Both time-local and time-nonlocal formulations may suffer from positivity and stability problems.\cite{vacchini_exact_2010}
The present methodology does not, by itself, guarantee the positivity of the RDM.\cite{breuer_theory_2002} 
On the other hand, the appearance of excessively large coherence elements at long times can serve as an indicator of the breakdown of the present approximation, as much as violations of positivity can signal the breakdown of non-secular Redfield theory.\cite{hartmann_accuracy_2020}

The framework developed here opens the way to exploring new types of QMEs based on different treatments of the bath dynamics. 
In particular, the development of more sophisticated bath ansatzes may help overcome some of the current limitations, most notably the difficulties in describing the long-time behavior of the coherences.

\section{Conclusions}
\label{sec:conclusions}

In this work, we have presented an alternative to the projection-operator technique for deriving quantum master equations, based on a formal decomposition of the total density matrix and a bath-state ansatz.
Formulated in an arbitrary basis, the approach yields time-nonlocal and time-local quantum master equations which generalize F\"{o}rster and modified Redfield theories for both populations and coherences, including non-equilibrium bath, non-secular, and coherent initial-condition effects.

Benchmarking against numerically exact methods for a molecular dimer, we found that each theory describes populations more accurately than coherences in its reference basis.
For populations, the time-nonlocal form performs better for F\"{o}rster theory, whereas the time-local form performs better for modified Redfield theory, which is accurate in both the delocalized and the localized limits but largely fails to interpolate between them.
In both theories, the initial-condition tensor, which is an inherent part of the present quantum master equation, improves the description of population and coherence dynamics at short times.
At long times, the theory allows for non-vanishing equilibrium coherences, but their quantitative description is often unreliable.
In particular, non-vanishing imaginary parts of stationary coherences in TNL-modified Redfield theory indicate that the theory is being applied outside its regime of validity.

The present quantum master equations are the simplest member of a family of equations defined by the choice of the bath-state ansatz.
Higher-order ansatzes may overcome the shortcomings in the description of long-time coherences, while ansatzes accounting for the bath evolution prior to the initial time make the approach suitable for calculating nonlinear response functions in ultrafast spectroscopy.
Beyond excitation energy transfer, the methodology can be applied to other problems of physical and chemical interest, such as electron transfer.

\section*{Supplementary Material}

Derivation of the time-nonlocal and time-local quantum master equations, details about the evaluation of the tensors using the cumulant expansion, and additional simulations.

\begin{acknowledgments}

The authors acknowledge fruitful discussions with Pavel Malý, Vladislav Sláma, and František Šanda.
M.B. acknowledges the Programme Johannes Amos Comenius under the MSCA Fellowships CZ-UK4 project MEET-UP (registration No. CZ.02.01.01/00/22\_010/00013392).
T.M. acknowledges the Czech Science Foundation (GAČR) grant no. 26-23570S.

\end{acknowledgments}

\section*{Data Availability Statement}

The data that support the findings of this study are available from the corresponding author upon reasonable request. 

\appendix

\section{Explicit form of the tensors evaluated using cumulant expansion}
\label{sec:cumulant_evaluation}

Using the bath-state ansatz [Eq.~\eqref{eq:bath_state_ansatz}], we evaluate the time-correlation functions entering the tensors in Eqs.~\eqref{eq:Dephasing_tensor}--\eqref{eq:Memory_kernel_tensor} by cumulant expansion.\cite{mukamel_principles_1995}
The symbolic evaluation of the cumulant expansion was performed using the \texttt{Quantarhei} package.\cite{mancal_tmancal74quantarhei_2026}
The detailed derivation is presented in the supplementary material.

The pure-dephasing tensor reads
\begin{equation}
    \mathcal{D}_{ab}(t) = \dot{g}_{aaaa}(t) + \dot{g}_{bbbb}^{*}(t) - 2 \Re \dot{g}_{aabb}(t),
\end{equation}
which is exact in the limit of vanishing interaction Hamiltonian $\hat{H}_{\mathrm{I}}$.
The initial-condition tensor reads
\begin{equation}
\begin{split}
   \mathcal{I}_{ab,cd}(t) =& \Big\{ (1 - \delta_{ac}) \delta_{db} \big[ i \tfrac{\Delta J_{ac}}{\hbar} + \dot{g}_{accc}(t) - \dot{g}_{acdd}^{*}(t) \big] \\
   & - (1 - \delta_{db}) \delta_{ac}  \big[ i \tfrac{\Delta J_{db}}{\hbar} + \dot{g}_{ccdb}(t) - \dot{g}_{dddb}^{*}(t) \big] \Big\} \\
   &\times e^{- i \omega_{cd} t - g_{cccc}(t) - g_{dddd}^{*}(t) + 2 \Re g_{ccdd}(t)},
\end{split}
\end{equation}
which is exact if the initial bath state is the ground-state equilibrium, $\hat{w}_{ab}(0) = \hat{w}^{(\mathrm{eq})}$.
Finally, the terms contributing to the memory-kernel tensor are
\begin{widetext}
\begin{equation}
\begin{split}
    &\mathcal{M}_{ab,cd}^{(1)}(t, \tau)
    = \delta_{db} \sum_{e} (1 - \delta_{ae}) (1 - \delta_{ec})
    \Big\{ \ddot{g}_{aeec}(\tau) \\
    & + \Big[ \tfrac{\Delta J_{ae}}{\hbar} + i \big( \dot{g}^{*}_{aedd}(t) - \dot{g}_{aecc}(t) + \dot{g}_{aecc}(\tau) - \dot{g}_{aeee}(\tau) \big) \Big] \Big[ \tfrac{\Delta J_{ec}}{\hbar} + i \big( \dot{g}^{*}_{ecdd}(t - \tau) - \dot{g}_{eccc}(t - \tau) + \dot{g}_{ecdd}(\tau) - \dot{g}_{ecee}(\tau) \big) \Big] \Big\} \\
    & \times e^{ - i \omega_{ed} \tau - g_{ccdd}(\tau) + g_{eedd}(\tau) + g_{eecc}(\tau) - g_{eeee}(\tau) + g_{ccdd}(t) + g^{*}_{eedd}(t) - g_{eecc}(t) - g^{*}_{dddd}(t) - g_{ccdd}(t - \tau) - g^{*}_{eedd}(t - \tau) + g_{eecc}(t - \tau) + g^{*}_{dddd}(t - \tau) }
\end{split}
\end{equation}
and
\begin{equation}
\begin{split}
    &\mathcal{M}_{ab,cd}^{(2)}(t, \tau) = (1 - \delta_{ac}) (1 - \delta_{db}) \Big\{ \ddot{g}_{acdb}(\tau) \\
    & + \left[ \tfrac{\Delta J_{db}}{\hbar} + i \left( \dot{g}^{*}_{dddb}(t) - \dot{g}_{ccdb}(t) + \dot{g}_{ccdb}(\tau) - \dot{g}_{aadb}(\tau) \right) \right] \left[ \tfrac{\Delta J_{ac}}{\hbar} + i \left(\dot{g}^{*}_{acdd}(t - \tau) - \dot{g}_{accc}(t - \tau) + \dot{g}_{acdd}(\tau) - \dot{g}_{acaa}(\tau) \right) \right] \Big\} \\
    & \times e^{- i \omega_{ad} \tau - g_{ccdd}(\tau) + g_{aadd}(\tau) + g_{aacc}(\tau) - g_{aaaa}(\tau) + g_{ccdd}(t) + g_{aadd}^{*}(t) - g_{aacc}(t) - g_{dddd}^{*}(t) - g_{ccdd}(t - \tau) - g_{aadd}^{*}(t - \tau) + g_{aacc}(t - \tau) + g_{dddd}^{*}(t - \tau) },
\end{split}
\end{equation}
\end{widetext}
while the others follow from complex conjugation.

\bibliography{references.bib}

\end{document}